\documentclass[acmsmall]{acmart}
\usepackage{amsmath,amsfonts}
\usepackage{algorithmic}
\usepackage{algorithm}
\usepackage{array}
\usepackage{textcomp}
\usepackage{url}
\usepackage{verbatim}
\usepackage{graphicx}

\usepackage{enumitem}
\usepackage{booktabs}
\usepackage{multirow}
\usepackage{adjustbox}
\usepackage{nicematrix}
\usepackage{colortbl}
\usepackage{arydshln}
\usepackage{xcolor}
\usepackage{tcolorbox}
\hypersetup{hidelinks}

\acmJournal{JACM}
\acmVolume{1}
\acmNumber{1}
\acmArticle{1}
\acmMonth{11}
\setcopyright{acmlicensed}
\copyrightyear{2026}
\acmYear{2026}
\acmDOI{XXXXXXX.XXXXXXX}
\renewcommand{\footnotetextcopyrightpermission}[1]{}
\AtBeginDocument{%
  \fancypagestyle{submissionpagestyle}[standardpagestyle]{%
    \fancyfoot[RO,LE]{\footnotesize Manuscript submitted to ACM}%
  }%
  \fancypagestyle{submissionfirstpagestyle}[firstpagestyle]{%
    \fancyfoot[RE,LO]{\footnotesize Manuscript submitted to ACM}%
    \fancyfoot[RO,LE]{\footnotesize\thepage}%
  }%
}

\NewDocumentCommand{\framecolorbox}{oommm}
 {%
  \IfValueTF{#1}
   {\IfValueTF{#2}
    {\fcolorbox{#3}{#4}{\makebox[#1][#2]{#5}}}
    {\fcolorbox{#3}{#4}{\makebox[#1]{#5}}}%
   }
   {\fcolorbox{#3}{#4}{#5}}%
 }
 
\newcommand{\tech}{\textit{TCG}}

\begin{document}

\title{Test-Centric Code Generation: Enhancing Test Diversity, Reliability, and Utilization}

\author{Chaohang Wen}
\authornote{Both authors contributed equally to this research.}
\affiliation{%
  \institution{School of Computer Software, Tianjin University}
  \city{Tianjin}
  \country{China}}
\email{wenchaohang@tju.edu.cn}

\author{Zhao Tian}
\authornotemark[2]
\affiliation{%
  \institution{School of Computer Software, Tianjin University}
  \city{Tianjin}
  \country{China}}
\email{tianzhao@tju.edu.cn}

\author{Shiqi Kuang}
\affiliation{%
  \institution{School of Computer Software, Tianjin University}
  \city{Tianjin}
  \country{China}}
\email{kuangshiqi@tju.edu.cn}

\author{Chaofan Tao}
\affiliation{%
  \institution{HUAWEI Technologies}
  \country{China}}
\email{tao.chaofan@huawei.com}

\author{Shaowei Wang}
\affiliation{%
  \institution{HUAWEI Technologies}
  \country{China}}
\email{wangshaowei19@huawei.com}

\author{Xiaohui Li}
\affiliation{%
  \institution{HUAWEI Technologies}
  \country{China}}
\email{lixiaohui33@huawei.com}

\author{Haoli Bai}
\affiliation{%
  \institution{HUAWEI Technologies}
  \country{China}}
\email{baihaoli@huawei.com}

\author{Lifeng Shang}
\affiliation{%
  \institution{HUAWEI Technologies}
  \country{China}}
\email{Shang.Lifeng@huawei.com}

\author{Junjie Chen}
\authornote{Junjie Chen is the corresponding author.}
\affiliation{%
  \institution{School of Computer Software, Tianjin University}
  \city{Tianjin}
  \country{China}}
\email{junjiechen@tju.edu.cn}

\renewcommand{\shortauthors}{Wen et al.}

\begin{abstract}

Large Language Models (LLMs) have made significant progress in code generation, yet the correctness of generated code remains a major challenge, particularly for complex programming tasks. 
Test-driven code generation offers a promising solution by leveraging automatically generated tests to guide code generation and verification. 
However, existing approaches often suffer from insufficient test correctness, limited test diversity, and inadequate utilization of test information. 
To address these limitations, we propose \tech{}, a test-centric code generation framework comprising three complementary components: Diverse Test Generation, which combines unit tests and property-based tests to improve behavioral coverage; Reliable Test Curation, which employs syntax checking and execution-based cross-validation to identify reliable tests; and Test-Centric Code Generation, which integrates test information into requirement understanding, code verification, and fault repair. 
We evaluate \tech{} using three representative LLMs across six function-level and repository-level code generation benchmarks, comparing it with nine representative baselines. 
Experimental results show that \tech{} consistently outperforms all applicable baselines across 18 experimental settings, achieving average improvements of 6.63\%$\sim$25.59\% in \textit{Pass@1}. 
These findings demonstrate the effectiveness of leveraging diverse, reliable tests throughout the code generation process.
\end{abstract}


\maketitle
\pagestyle{submissionpagestyle}
\thispagestyle{submissionfirstpagestyle}

\section{Introduction}
\label{sec:introduction}

Code generation aims to automatically produce source code that satisfies given programming specifications and serves as a fundamental capability for intelligent software development~\cite{jiang2026survey,tian2026advancing,tian2026aligning}.
In recent years, the rapid advancement of Large Language Models (LLMs), exemplified by Claude~\cite{anthropic2026opus48} and DeepSeek~\cite{liu2025deepseek}, has led to substantial progress in code generation~\cite{tao2026swelego,du2026legorl}, offering new opportunities to reduce programming effort and improve software development efficiency.
Despite these advances, however, LLMs still struggle to generate correct code for complex programming tasks~\cite{shican,jimenez2024swe,tian2026agent,tian2026llvm}. 
Generated programs may contain functional defects and fail to meet the quality requirements of practical software development~\cite{liu2023your,zhong2024can,wang2026swereview}.
Therefore, improving the correctness and reliability of LLM-generated code remains a critical challenge in intelligent software development.

To improve code generation performance, recent studies have begun to incorporate the principles of Test-Driven Development (TDD)~\cite{mathews2024test,piya2024llm4tdd,han2026tdflow} into the code generation process. 
These approaches~\cite{mathews2024test,tian2025fixing} use test cases and execution feedback to validate generated code and iteratively refine it. 
For example, $\mu$FiX~\cite{tian2025fixing} employs test-feedback-driven strategies that leverage publicly available test cases to help models refine specification understanding and improve code generation. 
However, such approaches typically rely on pre-existing public test cases, which may not adequately reflect the testing conditions encountered in real-world software development~\cite{chen2025revisit,han2026tdflow}. 
On the one hand, publicly available tests often cover only a limited set of input scenarios and may fail to fully characterize the program behaviors required by complex specifications~\cite{liu2023your,huang2023agentcoder}. 
On the other hand, manually provided test cases may be unavailable for many practical development tasks~\cite{chen2025revisit}. 
Consequently, relying solely on manually provided tests may not offer sufficiently comprehensive and reliable guidance for code generation. 
To address this limitation, researchers have further explored test-driven code generation, which uses LLMs to automatically generate test cases and employs them to guide subsequent code generation~\cite{huang2023agentcoder,dong2025contested}. 
For example, TDFlow~\cite{han2026tdflow} automatically generates bug-reproducing tests before generating code patches and uses test execution results to verify whether the patches correctly resolve the reported issues.  
By integrating test generation with code generation, these approaches extend the applicability of test-driven techniques and offer new opportunities to improve code generation effectiveness.

Despite this progress, existing test-driven code generation techniques have yet to fully exploit the potential of testing to improve code quality. 
We argue that the key bottlenecks extend beyond whether tests can be generated automatically: \textbf{\textit{Tests must be sufficiently reliable, sufficiently diverse, and effectively leveraged throughout the code generation process}}. 
Specifically, existing approaches face three interrelated challenges.
\textit{First, insufficient test correctness undermines the reliability of testing guidance.} 
LLM-generated tests may contain syntax errors, incorrect expected outputs, or invalid program properties due to hallucinations and misunderstandings of complex specifications. 
Without adequate validation, such tests can provide misleading feedback, causing correct code to be rejected and defective code to be accepted.
\textit{Second, insufficient test diversity limits behavioral coverage.} 
Existing approaches often emphasize concrete input-output examples while overlooking boundary conditions, special scenarios, and general behavioral constraints. 
Consequently, even correct tests may fail to expose important defects, resulting in incomplete verification.
\textit{Third, insufficient test utilization limits the effectiveness of test-driven code generation.} 
Existing approaches primarily use tests for post-generation verification or rely on raw execution logs for repair, underexploiting their semantic information. 
Beyond pass-or-fail judgments, tests can guide requirement understanding, clarify expected behavior, and support targeted fault localization and repair. 
Failing to leverage this information throughout code generation limits the potential benefits of test-driven techniques.

To address these challenges, we propose \textbf{\tech{}}, a novel test-centric code generation framework that aims to improve LLM code generation by producing reliable and diverse tests and systematically integrating test information throughout the code generation process. 
Unlike existing approaches that primarily use tests to verify code after generation, \tech{} treats tests as central artifacts connecting requirement understanding, code verification, and fault repair. 
To this end, \tech{} comprises three complementary components that address test diversity, test reliability, and effective test utilization.
First, to address insufficient test diversity, the \textbf{Diverse Test Generation} component enhances test diversity from two complementary perspectives: test dimensions and test coverage. 
Regarding test dimensions, the component jointly generates unit tests and property-based tests, exploiting their complementary capabilities to characterize program behavior. 
Regarding test coverage, it employs a test-space partitioning strategy to guide unit test generation across different categories of scenarios and a property knowledge base to guide property-based test generation toward representative behavioral constraints. 
Together, these strategies broaden the range of program behaviors captured by the generated tests.
Second, to address insufficient test correctness, the \textbf{Reliable Test Curation} component progressively improves the reliability of the tests through syntax checking and execution-based semantic cross-validation. 
Specifically, the component first employs static parsing tools to detect syntax errors in generated tests and attempts to correct tests that fail parsing. 
It then exploits the complementary ways in which unit tests and property-based tests characterize program behavior to assess their reliability through an execution-based cross-validation mechanism. 
By selecting high-confidence tests, this component reduces the risk that unreliable tests will mislead subsequent code generation and repair.
Third, to address insufficient test utilization, the \textbf{Test-Centric Code Generation} component integrates test information into three key stages: requirement understanding, code verification, and fault repair. 
Rather than restricting tests to final correctness judgments, this component uses them continuously throughout these stages, enabling tests to guide requirement interpretation, provide informative verification feedback, and support targeted fault repair. 
In this way, \tech{} fully exploits the guidance that tests can provide throughout the code generation process.

We conduct extensive experiments on six widely used function-level and repository-level code generation benchmarks: APPS~\cite{hendrycks2measuring}, CodeContests~\cite{li2022competition}, LiveCodeBench~\cite{jain2025livecodebench}, USACO~\cite{shican}, RepoExec~\cite{le2025impacts}, and SWE-bench~\cite{jimenez2024swe}. 
We evaluate \tech{} using three representative LLMs: DeepSeek~\cite{liu2025deepseek}, Gemini~\cite{comanici2025gemini}, and Claude~\cite{anthropic2026opus48}. 
The results show that \tech{} consistently outperforms nine representative or state-of-the-art test-driven code generation baselines in their respective evaluation settings, achieving the best performance across all 18 experimental settings (6 benchmarks $\times$ 3 LLMs).
Specifically, in terms of \textit{Pass@1}, \tech{} achieves an average relative improvement of 6.63\%$\sim$25.59\% over all nine baseline methods. 
In addition, we systematically investigate the contributions of the three main components and their key strategies through eight ablation variants, revealing their individual impacts and complementary effects on overall performance. 
We further analyze the effects of key hyperparameters to assess the stability of \tech{} and the suitability of its default settings.
Finally, we evaluate generated tests in terms of test accuracy and test coverage. 
The results demonstrate that \tech{} achieves the best performance on both metrics, providing further empirical evidence for the reliability and diversity of tests generated by \tech{}.

The main contributions are summarized as follows:
\begin{itemize}[noitemsep, topsep=0pt, leftmargin=*, align=left]
    \item \textbf{Novel Technical Framework:} 
    We propose \tech{}, a test-centric code generation framework comprising three complementary components: Diverse Test Generation, Reliable Test Curation, and Test-Centric Code Generation. 
    These components improve test diversity and reliability while integrating test information throughout requirement understanding, code verification, and fault repair, thereby enhancing LLM code generation capabilities.
    
    \item \textbf{Comprehensive Empirical Evaluation:}
    We systematically compare \tech{} against nine test-driven code generation baselines across three LLMs and six benchmarks. 
    \tech{} achieves the best performance across all 18 experimental settings. 
    We further conduct ablation studies, hyperparameter analysis, and test quality analysis to assess the effectiveness and stability of our design choices and investigate the relationship between test quality and code generation performance.

    \item \textbf{Public Research Artifact:} 
     We release the source code and datasets required for our study on the project homepage~\cite{tcg_page} to facilitate the reproduction of our experimental results and support further research and practical applications in test-driven code generation.     
\end{itemize}

\section{Motivation}
\label{sec:motivation}

\begin{figure*}[t]
    \centering
    \includegraphics[width=\textwidth]{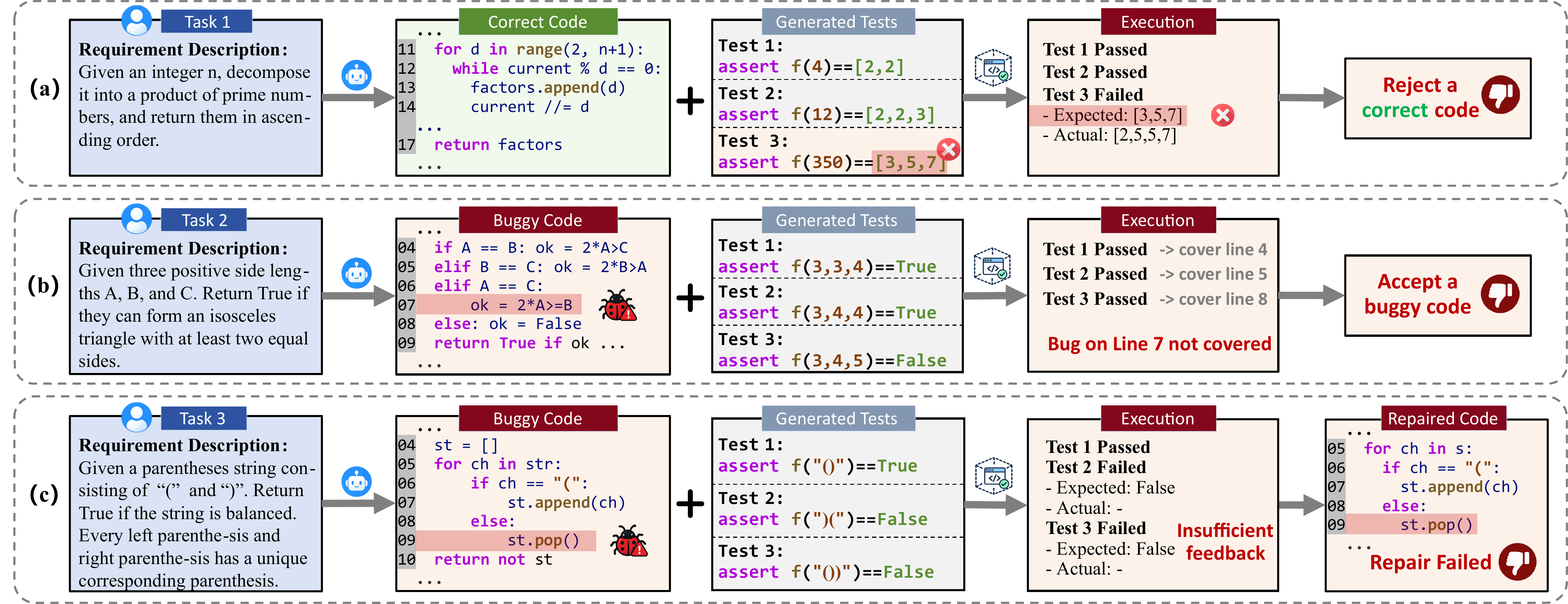}
    \caption{Three illustrative examples for explaining our motivation}
    \label{fig:motivation}
    \vspace{-5mm}
\end{figure*} 

To motivate the design of \tech{}, we present three real-world examples (shown in Figure~\ref{fig:motivation}) that illustrate the necessity of its three key components: diverse test generation (Section~\ref{subsec:test_gen}), reliable test curation (Section~\ref{subsec:cross_validation}), and test-centric code generation (Section~\ref{subsec:code_gen}).

As shown in Figure~\ref{fig:motivation}(a), the task requires decomposing an integer into its prime factors and returning them in ascending order, including repeated factors.
For the input $350$, the generated test incorrectly specifies $[3,5,7]$ as the expected output, whereas the correct output is $[2,5,5,7]$.
Consequently, an implementation that correctly satisfies the task specification is incorrectly rejected by the test.
More importantly, if such a failure is directly used to guide subsequent repair without first validating the test, the model may modify an otherwise correct implementation to conform to the erroneous expectation.
This example demonstrates that the effectiveness of test-driven code generation depends not only on test execution but also on the reliability of the tests themselves.
\textit{It therefore motivates reliable test curation to identify and exclude erroneous tests before they are used to guide code generation and fault repair.}

As shown in Figure~\ref{fig:motivation}(b), the task determines whether three positive side lengths $A$, $B$, and $C$ form an isosceles triangle.
The three generated tests cover the configurations $A=B$, $B=C$, and three distinct side lengths, but omit the case $A=C$.
This omission leaves the corresponding branch untested, where line~7 incorrectly uses the non-strict inequality $2A \geq B$ instead of the required strict inequality $2A > B$.
For example, the implementation incorrectly accepts $(A,B,C)=(2,4,2)$, although these lengths cannot form a valid triangle.
Notably, all three generated tests have correct expected outputs, yet their limited behavioral coverage fails to expose the defect, allowing the incorrect implementation to pass the available tests.
This example highlights that test correctness alone is insufficient: an effective test suite must also cover diverse input configurations and boundary conditions.
\textit{It therefore motivates diverse test generation to improve behavioral coverage and expose defects that would otherwise remain undetected.}

As shown in Figure~\ref{fig:motivation}(c), the task requires determining whether a string of parentheses is balanced.
The implementation uses a stack to track unmatched opening parentheses.
However, both failing inputs, ``\texttt{)(}'' and ``\texttt{())}'', contain a prefix with more closing than opening parentheses.
When processing an unmatched closing parenthesis, the implementation invokes the unguarded \texttt{st.pop()} operation at line~9, causing an attempt to pop from an empty stack.
Existing test-driven code generation approaches~\cite{chen2024teaching,shinn2023reflexion,huang2023agentcoder} typically leverage test execution feedback during the repair stage, after an initial implementation has been generated.
Moreover, such feedback is often limited to coarse-grained information, such as actual execution errors and expected outputs, which provides insufficient guidance for pinpointing the underlying fault.
To illustrate this limitation, we apply the popular AgentCoder~\cite{huang2023agentcoder} baseline to repair the buggy implementation.
Although AgentCoder receives the test execution feedback, it fails to identify the unguarded stack operation as the root cause and retains the defective \texttt{st.pop()} operation in its repair attempt, leaving the bug unresolved.
This example highlights two limitations of existing approaches: they primarily exploit test information during post-generation repair rather than throughout the code generation process, and they rely on coarse-grained execution feedback that provides limited support for effective fault localization and repair.
\textit{This motivates test-centric code generation, which systematically leverages fine-grained test information and execution diagnostics throughout the code generation process (i.e., requirement understanding, code verification, and fault repair).}

\section{Approach}
\label{sec:approach}

\begin{figure*}[t]
    \centering
    \includegraphics[width=\textwidth]{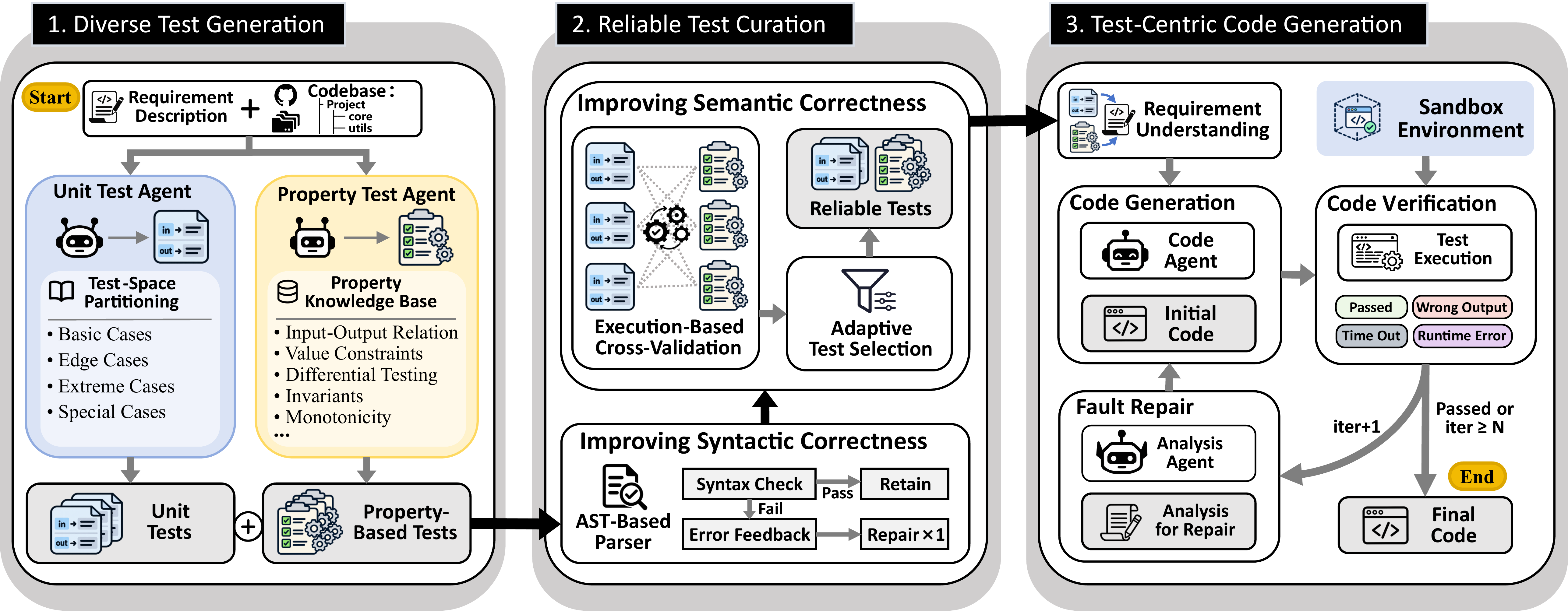}
    \caption{The overview of \tech{}}
    \label{fig:overview}
    \vspace{-5mm}
\end{figure*} 

We propose \tech{}, a test-centric code generation framework designed to effectively leverage the role of test cases throughout the LLM-based code generation process and thereby improve code generation performance.
As illustrated in Figure~\ref{fig:overview}, \tech{} consists of three components. 
First, \textbf{diverse test generation} (Section~\ref{subsec:test_gen}) enhances test diversity by expanding test dimensions and coverage through unit tests, property-based tests, systematic scenario partitioning, and a property knowledge base. 
Second, \textbf{reliable test curation} (Section~\ref{subsec:cross_validation}) improves test reliability through syntax checking, execution-based cross-validation between unit tests and property-based tests, and adaptive confidence-based selection. 
Finally, \textbf{test-centric code generation} (Section~\ref{subsec:code_gen}) leverages curated tests throughout requirement understanding, code verification, and fault repair, providing continuous guidance and feedback to improve code generation performance.

\subsection{Diverse Test Generation}
\label{subsec:test_gen}
In LLM-based test-driven workflows, tests can be generated from natural-language requirements before a corresponding implementation or patch is available~\cite{ahmed2025otter}. 
Prior studies~\cite{cao2026ranking,ma2025rethinking,liu2023your} highlight the importance of test coverage and diversity for improving and rigorously evaluating LLM-generated code. 
However, existing LLM-based test generation approaches still struggle to cover targeted branches and execution paths~\cite{wang2025testeval}. 
The generated tests tend to concentrate on a small number of typical scenarios, making it difficult to adequately cover the input space and behavioral constraints that a program may encounter. 
When a test suite fails to cover potential erroneous behaviors, the implementation may pass these limited tests and consequently appear correct, leading to an overestimation of code correctness~\cite{liu2023your}.
This limitation further hinders the applicability of test-driven code generation in real-world software development scenarios. 
To address this issue, we enhance test diversity from two complementary perspectives, i.e., test dimensions and test coverage. 
On the one hand, we introduce different types of tests to characterize the expected program behavior from multiple perspectives. 
On the other hand, we systematically design test inputs and behavioral constraints to expand the range of program behaviors covered by each test type. 
Specifically, we generate both unit tests and property-based tests, and design dedicated coverage enhancement strategies for each type.

\textbf{\textit{Increase Test Dimensions.}}
To increase the diversity of test dimensions, we first generate unit tests and property-based tests simultaneously based on the user requirements. The two test types are generated by a unit test agent and a property test agent, respectively. 
Representative test-guided code generation approaches~\cite{mathews2024test,chencodet,tian2025fixing} use example-based unit tests, which specify concrete inputs and check program behavior by comparing actual outputs with expected outputs. 
Unit tests provide explicit and executable behavioral examples; however, their effectiveness is highly dependent on the selection of test inputs. 
For programs with complex logic or large input spaces, the number of possible test inputs and their combinations can be enormous, making it difficult to achieve sufficient coverage merely by enumerating concrete input-output pairs.
Consequently, even if the generated implementation passes all existing unit tests, potential defects may remain undetected.

In contrast, property-based testing does not require explicitly enumerating a large number of concrete input-output pairs. 
Instead, it checks general properties or invariants over a range of automatically generated test inputs~\cite{claessen2000quickcheck,goldstein2024property,bose2025prompts}. 
For example, for a sorting algorithm, a unit test may specify a concrete input array and its expected sorted result, whereas a property-based test may define a general constraint such as preservation of array length before and after sorting for any valid input array. 
Thus, unit tests primarily focus on concrete behavioral instances, whereas property-based tests describe general constraints that program behavior must satisfy. 
These two test dimensions are inherently complementary: unit tests can validate concrete behaviors explicitly specified by the requirements, while property-based tests can explore a broader behavioral space characterized by general properties. 
By incorporating both test dimensions, \tech{} describes requirements from different levels of abstraction and perspectives, thereby improving the diversity of generated tests.

\begin{figure}[t!]
    \centering
    \includegraphics[width=0.75\columnwidth]{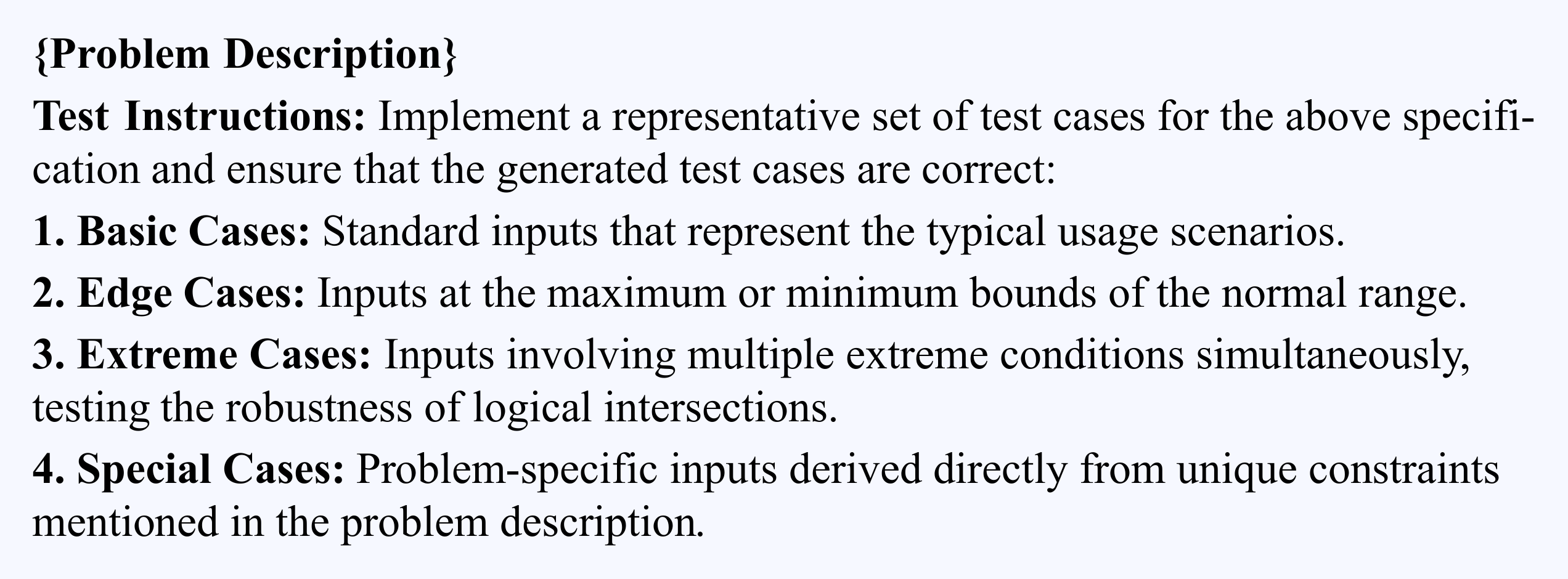}
    \caption{Prompt template for generating unit tests}
    \label{fig:prompt1}
    \vspace{-5mm}
\end{figure}

\textbf{\textit{Enhance Test Coverage.}}
To further improve test coverage, we design dedicated coverage enhancement strategies for unit tests and property-based tests, respectively, to prevent the test generation process from becoming overly concentrated on common or shallow scenarios. 
For unit tests, we explicitly partition the potential test space into four complementary categories: 
(1) \textit{Basic cases} cover the expected behavior of the program under normal inputs and typical usage scenarios; 
(2) \textit{Edge cases} focus on inputs or outputs close to the boundaries imposed by the corresponding constraints; 
(3) \textit{Extreme cases} further combine multiple extreme conditions to evaluate the robustness of the program under complex interactions among constraints;
(4) \textit{Special cases} target explicitly specified special constraints, exceptional conditions, or exception-handling rules in the requirements. 
By structurally partitioning the test space, we guide the unit test agent to systematically generate unit tests from different categories, rather than repeatedly generating tests around a small number of typical examples. 
Figure~\ref{fig:prompt1} presents the detailed system prompt template, which explicitly specifies these test categories and their corresponding generation requirements, thereby guiding the unit test agent toward more comprehensive unit tests.

\begin{figure}[t!]
    \centering
    \includegraphics[width=0.75\columnwidth]{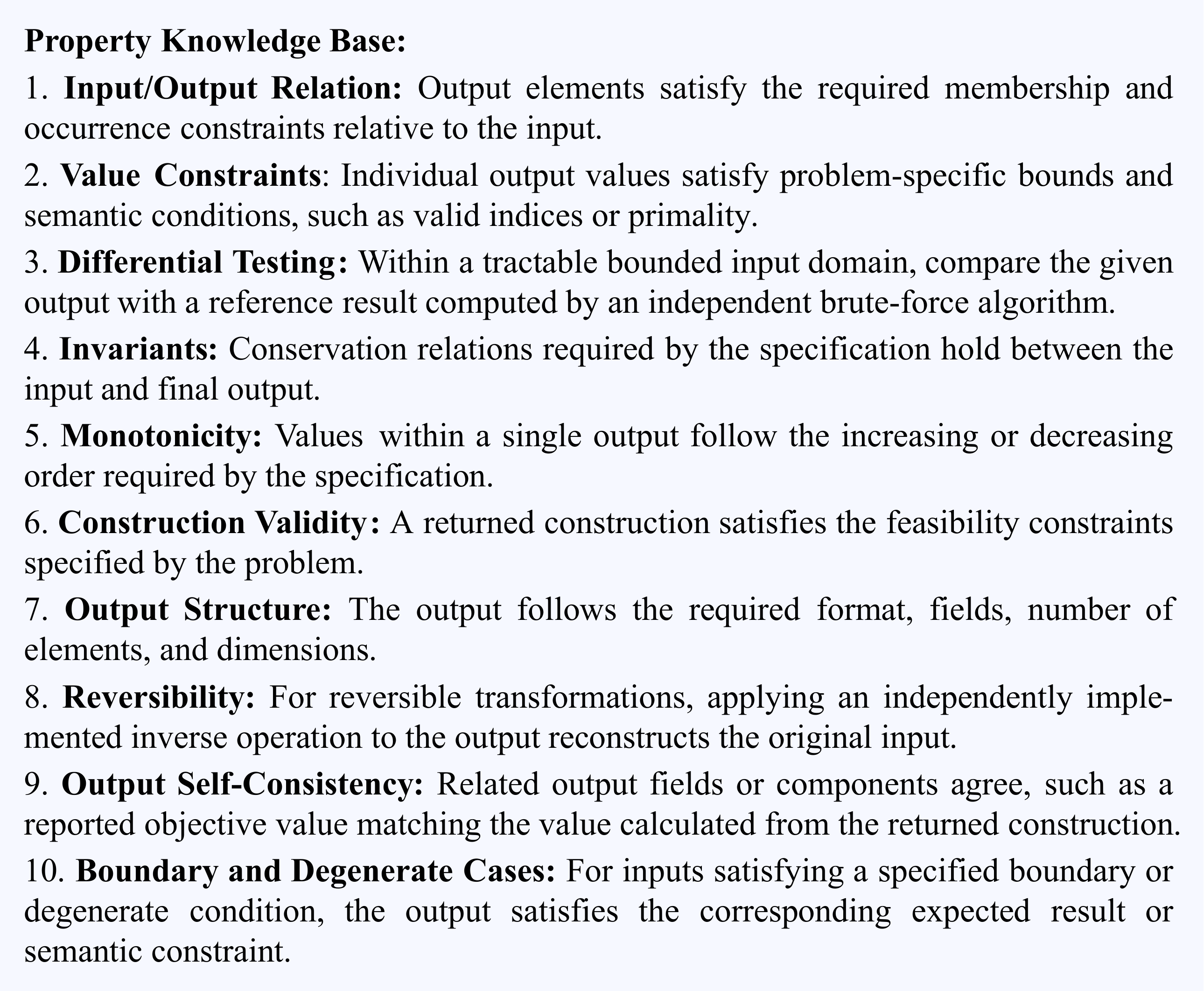}
    \caption{10 predefined testing properties}
    \label{fig:prompt2}
    \vspace{-5mm}
\end{figure}

For property-based testing, we construct a property knowledge base containing 10 predefined testing properties, as illustrated in Figure~\ref{fig:prompt2}.
Each property consists of a rule description and corresponding reference examples, providing reusable testing knowledge for the property test agent. 
During test generation, the property test agent identifies properties from the knowledge base based on the requirements of the current task and further instantiates them into concrete property-based tests. 
For example, different tasks may be associated with properties concerning data-structure invariants, input-output consistency, mathematical relationships, or state preservation before and after an operation. 
This design further broadens the coverage and diversity of property-based tests. 
Through this module, we generate a diverse set of unit tests and property-based tests, providing more comprehensive validation evidence for subsequent test-driven code generation.

\subsection{Reliable Test Curation}
\label{subsec:cross_validation}

After generating diverse unit tests and property-based tests, we further curate the generated test cases to obtain a reliable test suite. 
Although LLM-based test generation methods can autonomously generate test cases from requirement descriptions, the generated tests may contain incorrect expected outputs and therefore fail to reflect the intended program behavior~\cite{chen2025revisit,dong2025contested}. 
This issue is particularly important in test-driven code generation, where test cases are not only used to validate the generated code but also directly participate in the feedback and decision-making process during code generation~\cite{shinn2023reflexion}. 
If a test contains an incorrect expected output or an invalid behavioral constraint, the LLM may attempt to satisfy the erroneous test rather than the actual requirements, potentially accepting defective implementations or being misled during subsequent code refinement~\cite{chen2025revisit}. 
To mitigate the negative impact of unreliable tests on code generation, we design a reliable test curation mechanism that improves the syntactic and semantic correctness of generated tests.

\textbf{\textit{Improving Test Syntactic Correctness.}}
LLM-generated test cases may contain syntax errors that prevent them from being parsed or executed~\cite{yang2026terminallego}. Directly using such tests in subsequent code generation not only fails to provide meaningful testing feedback but may also cause the LLM to incorrectly attribute test execution failures to defects in the target implementation, thereby interfering with the code generation process.
We therefore first perform lightweight syntactic correction on the generated tests. Specifically, after generating unit tests and property-based tests, \tech{} invokes an AST-based parser~\cite{python_ast} to perform a lightweight syntax check on each test case. Tests that are successfully parsed are directly retained. For tests containing syntax errors, the parser-generated error messages are fed back to the test generation agent, which is allowed one repair attempt based on the reported error locations and error types. The repaired tests are then parsed once more and discarded if parsing still fails. 
Since this process relies solely on static parsing and does not require execution of the target program, it can efficiently filter syntactically invalid tests with low additional computational overhead, thereby ensuring the basic syntactic correctness of the retained tests.

\textbf{\textit{Improving Test Semantic Correctness.}}
Test syntactic validity does not necessarily imply test semantic correctness. 
A test may execute successfully while still containing an incorrect expected output, an invalid constraint, or testing logic that is inconsistent with the user requirements. 
Compared with syntactic errors, such semantic errors are more difficult to detect and may exert a more substantial misleading effect on test-driven code generation. 
Therefore, after syntactic checking, we further design an execution-based cross-validation mechanism that exploits the semantic complementarity between unit tests and property-based tests to assess test reliability through cross-type consistency. 
For clarity, we denote the generated unit test set as $UT = \{ut_1, ut_2, \ldots, ut_i, \ldots, ut_m\}$ and the property-based test set as $PT = \{pt_1, pt_2, \ldots, pt_j, \ldots, pt_n\}$. 
Each unit test $ut_i$ consists of an input and its expected output, i.e., $ut_i = (input_i, output_i)$. 
For each pair of unit test $ut_i$ and property-based test $pt_j$, \tech{} uses the concrete input $input_i$ and expected output $output_i$ specified by the unit test as inputs to the property-based test and executes $pt_j(input_i, output_i)$. 
If the property-based test passes, the concrete input-output behavior specified by the unit test satisfies the general constraint defined by the property. 
Agreement between concrete input-output examples and general semantic constraints provides complementary evidence for assessing test reliability. 
We therefore use cross-type consistency as a heuristic signal to rank and select tests. 
For each pair $(ut_i, pt_j)$, successful cross-validation increases the confidence score of $ut_i$.
Then, we linearly map the unit test scores to $[-1,1]$ to obtain signed weights. 
Finally, for each pair $(ut_i, pt_j)$, we update the confidence score of $pt_j$ by adding the weight of $ut_i$ if cross-validation succeeds and subtracting it otherwise.

After obtaining a confidence score for each test case, we further select a reliable subset from the original test set. 
A straightforward approach is to manually specify a confidence threshold and retain all tests whose confidence scores exceed this threshold. 
However, programming problems can differ substantially in their complexity and testing spaces, which may lead to considerable variation in the distribution of test confidence scores across tasks. 
Using a fixed empirical threshold would require manual adjustment for different tasks and could either filter out valid tests too aggressively for some tasks or retain too many low-quality tests for others, thereby limiting the generality and scalability of the approach.
To avoid reliance on manually specified fixed thresholds, we adopt an adaptive thresholding strategy inspired by \textit{Otsu's thresholding method}~\cite{otsu1979threshold}. 
Given the confidence scores within each test type, \tech{} partitions the tests into a high-confidence group and a low-confidence group according to a candidate threshold, and searches for the threshold $\tau$ that maximizes the \textit{between-class variance} between the two groups. 
We then retain tests with confidence scores higher than $\tau$ as the reliable test set. 
To prevent the final test set from becoming empty when too few tests are generated or when the confidence distribution does not exhibit a clear separation, we additionally introduce a fallback strategy. 
Specifically, if the resulting high-confidence group is empty, we select the test with the highest confidence score as the final test set. 
This strategy guarantees that each programming task has at least one test from each nonempty candidate set available for subsequent code generation. 
Ultimately, the curated reliable test set is used in the subsequent test-driven code generation process, providing more effective guidance and feedback.

\subsection{Test-Centric Code Generation}
\label{subsec:code_gen}

Several execution-feedback-based code generation approaches~\cite{chen2024teaching,shinn2023reflexion,le2022coderl} execute tests after generating code and use the resulting feedback to evaluate or refine candidate implementations. 
When feedback is restricted to pass/fail outcomes, it does not expose the detailed semantic constraints or runtime evidence that can help diagnose failures. 
To fully exploit the role of testing throughout code generation, we propose a test-centric code generation strategy that transforms tests from traditional ``post-generation validators'' into core artifacts throughout the entire code generation process. 
Specifically, \tech{} continuously leverages test information across three stages: \textbf{requirement understanding}, \textbf{code verification}, and \textbf{fault repair}. 
In this way, tests are used not only to assess the generated code, but also to help the code agent understand requirements and the analysis agent diagnose failures and formulate repair plans.

\textbf{\textit{Test-Driven Requirement Understanding.}}
Before code generation, \tech{} provides the curated unit tests and property-based tests to the code agent as important supplementary information beyond the programming requirements. 
This enables the agent to establish a more complete and accurate understanding of the task~\cite{tian2026aligning,tian2026wisespec,kuang2026reagent,yin2026improving}. 
Programming requirements typically describe developers' high-level intentions, such as target functionality and specific constraints. 
However, natural-language requirements may be incomplete, semantically ambiguous, or lacking in implementation details. 
In contrast, test cases provide more concrete and executable behavioral specifications. 
Unit tests describe the expected program behavior in specific scenarios through concrete inputs and outputs, while property-based tests further characterize constraints that the program must satisfy over a broader input space through general properties and invariants. 
By jointly providing the requirement description and test information, the code agent can understand the programming task from two complementary perspectives, i.e., high-level functional intent and concrete behavioral constraints. 
Before generating the code, the agent can therefore explicitly identify the functionality that the target program should implement and the key specification constraints that it must satisfy.

\textbf{\textit{Test-Driven Code Verification.}}
After code generation, \tech{} executes the target program against the curated tests to verify whether the implementation satisfies the expected behavior, while producing fine-grained test execution reports. 
Rather than providing the analysis agent with only shallow pass/fail feedback, \tech{} further collects the inputs, outputs, exceptions, stack traces, and runtime information produced during failed test executions. 
These details provide more comprehensive evidence for subsequent fault localization and repair.
For unit tests, \tech{} collects different types of failure information according to the test execution results:
(1) \textit{Wrong Output}: For a failed test, \tech{} records the test input, expected output, actual output, and the specific discrepancies between them, enabling the analysis agent to explicitly identify the deviation between the generated implementation and the expected behavior.
(2) \textit{Runtime Error}: \tech{} records the exception type, error message, stack trace, error-triggering line number, and corresponding source code, thereby helping the analysis agent localize the specific execution point responsible for the program failure.
(3) \textit{Timeout Error}: \tech{} records the input that triggers the timeout and the corresponding execution time, providing evidence of potentially inefficient implementations, infinite loops, or non-terminating executions.
\tech{} executes each property-based test on the inputs and their corresponding program-generated outputs to check whether they satisfy the predefined semantic assertions.
When a property-based test fails, \tech{} does not merely report the test failure. 
Instead, it further maps the observed output discrepancy to a violation of the corresponding property, thereby helping the analysis agent understand the underlying nature of the failure. 
These fine-grained execution details constitute a more informative test report for subsequent fault repair.

\begin{figure}[t!]
    \centering
    \includegraphics[width=0.75\columnwidth]{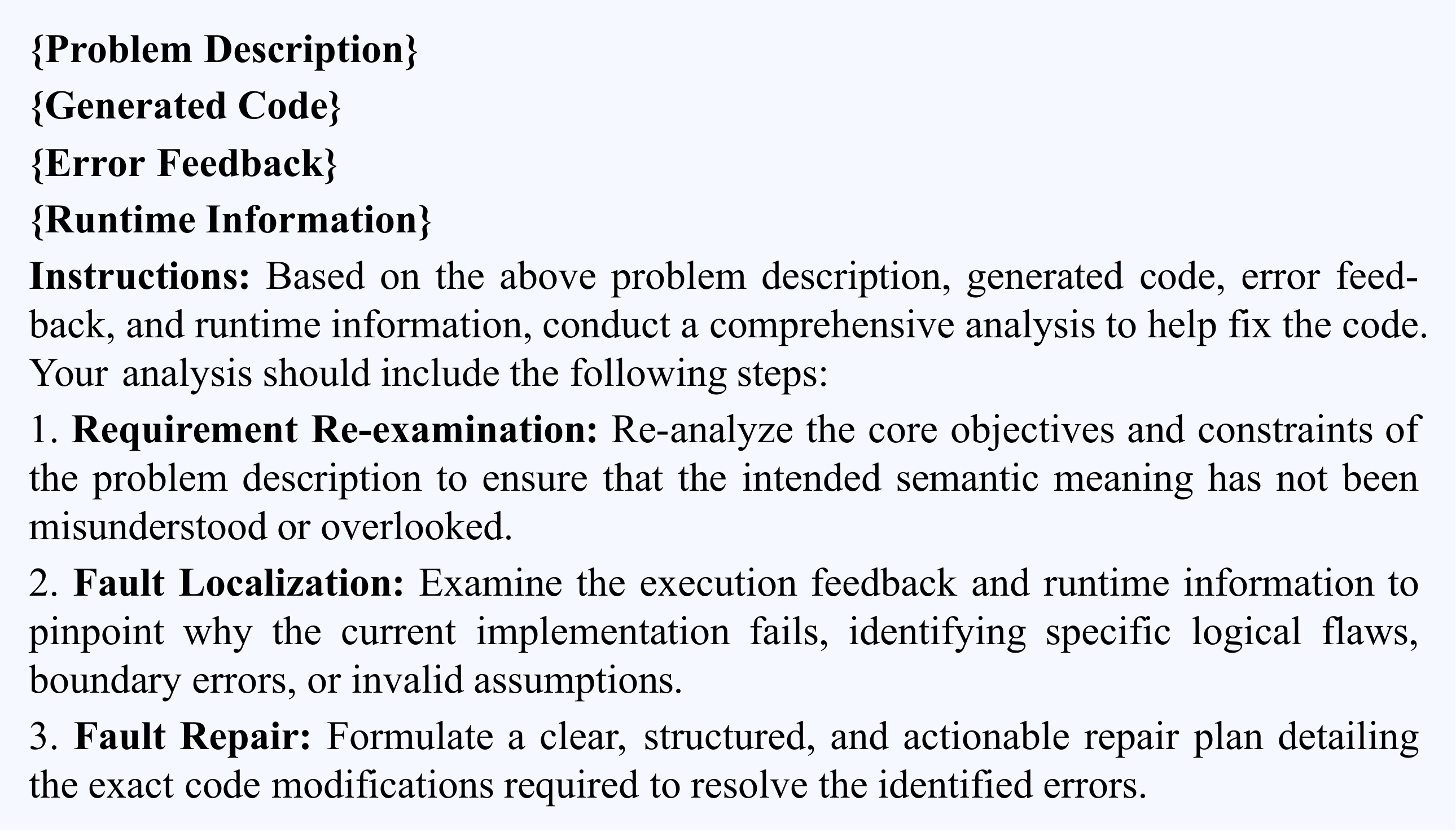}
    \caption{Prompt template for repair analysis}
    \label{fig:prompt3}
    \vspace{-5mm}
\end{figure}

\textbf{\textit{Test-Driven Fault Repair.}}
When the generated code fails to pass all curated tests, \tech{} further performs fault repair based on the aforementioned test execution results and fine-grained test reports. 
As illustrated in Figure~\ref{fig:prompt3}, \tech{} organizes the repair process around test feedback, including requirement re-examination, fault localization, and targeted fault repair.
First, the analysis agent re-examines the programming requirements in light of the generated code and failure feedback, determining whether the failure results from an incorrect interpretation of the requirements or the behavioral constraints specified by the tests.
Next, the analysis agent examines the dynamic execution information provided by the failed tests to inspect the program execution process and localize the code locations and potential root causes associated with the failure.
After identifying the underlying cause, the analysis agent generates a targeted repair plan, which the code agent then follows to produce the corresponding code modifications.
The repaired code is then re-entered into the code verification stage to determine whether the original problem has been resolved and to check whether any other errors exist.
This process is iteratively performed until the generated code passes all curated tests or reaches a predefined maximum number of repair iterations, denoted as $N$.
If the code still fails to pass all curated tests after $N$ iterations, \tech{} selects the code version with the highest test-passing rate among all generated versions as the final output. 
Overall, Test-Centric Code Generation transforms tests from end-stage validation tools in the traditional code generation pipeline into core artifacts that support the entire code generation process. 
Tests first help the code agent understand the requirements and concrete behavioral constraints, then verify the generated implementation through execution, and finally provide fine-grained feedback for fault localization and repair. 
In this way, \tech{} establishes a test-centric closed-loop code generation process, in which test information is continuously leveraged at different stages of code generation, thereby improving the effectiveness of generated code.

\section{Evaluation Design}
\label{sec:evaluation_design}

Our study investigates the following four research questions:
\begin{itemize}[leftmargin=10pt]
    \item \textbf{RQ1:} How effective and efficient is \textit{\tech{}} compared with state-of-the-art techniques?
    \item \textbf{RQ2:} How does each main component of \textit{\tech{}} contribute to its overall effectiveness?
    \item \textbf{RQ3:} How do different hyperparameter settings affect the effectiveness of \tech{}?
    \item \textbf{RQ4:} What is the quality of the test cases generated and curated by \textit{\tech{}}?
\end{itemize}

\subsection{Benchmarks}
\label{subsec:benchmarks}

To comprehensively evaluate the effectiveness of \tech{}, we select six representative function-level and repository-level code generation benchmarks:

\begin{itemize}[label=\textbullet, labelindent=0pt, leftmargin=*, labelsep=0.5em]
    \item \textbf{APPS}~\cite{hendrycks2measuring} comprises 10,000 programming problems collected from online programming platforms, covering diverse algorithmic challenges and edge cases.
    Following prior studies~\cite{bose2025prompts,huang2024code}, we randomly sample 100 problems from the test set according to its difficulty distribution to balance evaluation cost and representativeness.
        
    \item \textbf{CodeContests}~\cite{li2022competition} contains competitive programming problems collected from platforms such as Codeforces. 
    These problems require sophisticated algorithm design and consideration of computational complexity. 
    We evaluate on all 165 programming problems using the extended version, which provides additional test cases for more rigorous evaluation.
    
    \item \textbf{LiveCodeBench}~\cite{jain2025livecodebench} is a continuously updated benchmark that collects newly released programming problems from platforms such as LeetCode, AtCoder, and Codeforces, helping mitigate potential training-data contamination.
    We evaluate on all 175 newly collected programming problems in its latest \texttt{release\_v6}.

    \item \textbf{USACO}~\cite{shican} contains 307 programming problems from the USA Computing Olympiad, accompanied by golden test cases, golden implementations, and analyses.
    Its problems emphasize complex problem modeling, algorithm design, and multi-step reasoning.
    We evaluate on all 307 problems.

    \item \textbf{RepoExec}~\cite{le2025impacts} comprises 355 code generation tasks that require implementing target programs based on their descriptions and dependency information.
    Each task provides dependency contexts at three scales: \textit{full}, \textit{medium}, and \textit{small}.
    We use the \textit{full}-context setting to evaluate code generation under long, dependency-rich contexts.

    \item \textbf{SWE-bench}~\cite{jimenez2024swe} evaluates real-world software issue resolution using GitHub issues and corresponding pull requests from 12 popular Python repositories. 
    Unlike conventional code generation benchmarks, it requires models to explore repositories, locate relevant code, and generate patches that resolve reported issues. 
    Given its substantial execution and reasoning costs, we randomly sample 100 tasks from SWE-bench Verified, following prior work~\cite{lindenbauer2025complexity,lin2026run,kuang2026reagent}.
\end{itemize}

\subsection{Metrics}
\label{subsec:metrics}

Following prior code generation studies~\cite{tian2025fixing, jiang2024self,tian2026wisespec}, we employ \textit{Pass@1} and \textit{AvgPassRatio} to evaluate the effectiveness of the studied code generation techniques, and \textit{\#Input Tokens}, \textit{\#Output Tokens}, and \textit{\$Cost} to evaluate their efficiency.

\textbf{\underline{\textit{Pass@1}}} measures the functional correctness of generated code. 
For each problem, an evaluated method produces a single code solution. 
The problem is considered successfully solved if the generated code passes all golden test cases provided by the benchmark. 
As reported in prior studies~\cite{fakhoury2024llm,jain2025livecodebench,tian2025fixing}, Pass@1 is one of the most rigorous and widely adopted evaluation metrics because it reflects the practical utility of the top-ranked result that developers are most likely to inspect and deploy. 
Higher Pass@1 values indicate better effectiveness.

\textbf{\underline{\textit{AvgPassRatio}}} provides a more fine-grained assessment of functional correctness. 
Unlike \textit{Pass@1}, which treats each generated code solution as either correct or incorrect, \textit{AvgPassRatio} computes the proportion of golden test cases passed by the generated code for each problem and then averages this proportion across all problems. 
This metric complements \textit{Pass@1} by capturing partial correctness and revealing the extent to which a method satisfies functional requirements, even when it fails on a small number of test cases. 
Higher \textit{AvgPassRatio} values indicate better effectiveness.

\textbf{\underline{\textit{\#Input Tokens}}} and \textbf{\underline{\textit{\#Output Tokens}}} measure the average numbers of input tokens and output tokens consumed by LLMs per task, respectively~\cite{tian2025fixing, dong2024self}.
Both metrics quantify the token-level consumption of each technique in the practical deployment.
Lower token consumption indicates higher efficiency.

\textbf{\underline{\textit{\$Cost}}} represents the average monetary cost of LLM API inference per task throughout the code generation process.
Lower cost indicates higher efficiency.

\subsection{Compared Techniques}
\label{subsec:baselines}

To comprehensively evaluate \tech{}, we compare it with six representative test-driven code generation techniques:

\begin{itemize}[label=\textbullet, labelindent=0pt, leftmargin=*, labelsep=0.5em]
    \item \textbf{CodeT}~\cite{chencodet} generates multiple candidate programs and unit tests, executes them jointly, and selects the final solution via dual execution agreement over the candidate programs and tests.
    
    \item \textbf{PBT-gen}~\cite{bose2025prompts} leverages property-based testing to evaluate generated programs against behavioral properties, exposing correctness issues that conventional unit tests may miss. 
    
    \item \textbf{$\mu$FiX}~\cite{tian2025fixing} combines thought-eliciting strategies with test-feedback-based strategies to improve specification understanding and iteratively refine generated code.
    
    \item \textbf{TGen}~\cite{mathews2024test} adopts the test-driven development paradigm by providing predefined tests and uses test failures to guide subsequent revisions.

    \item \textbf{AgentCoder}~\cite{huang2023agentcoder} employs specialized programmer, test designer, and test executor agents to iteratively generate tests, execute candidate programs, and refine failed solutions based on execution feedback.

    \item \textbf{PGS}~\cite{he2026pgs} generates property-oriented, structurally minimal feedback and uses simple failing counterexamples to guide iterative code refinement.    
\end{itemize}

As these techniques are not directly applicable to repository-level software issue resolution (i.e., SWE-bench), we additionally compare \tech{} with three state-of-the-art techniques that leverage LLM-generated tests for code generation:

\begin{itemize}[label=\textbullet, labelindent=0pt, leftmargin=*, labelsep=0.5em]

    \item \textbf{Otter}~\cite{ahmed2025otter} generates issue-reproduction tests before patch generation. In our implementation, we use these tests to validate generated patches and guide subsequent corrections.

    \item \textbf{TDFlow}~\cite{han2026tdflow} decomposes repository-level repair into specialized agents for patch generation, test generation, and debugging, iteratively refining patches based on test feedback.

    \item \textbf{SWE-Doctor}~\cite{guo2026swe} generates multifaceted bug-reproduction tests from issue descriptions and leverages execution-based diagnoses and test-generation-derived localization information to guide patch generation.
\end{itemize}

\subsection{Implementation Details}
\label{subsec:implementation_details}

We evaluate \tech{} using three representative LLMs: \textit{DeepSeek-V3.2}~\cite{liu2025deepseek}, an open-weight model; \textit{Gemini-2.5-Flash-Lite}~\cite{comanici2025gemini}, a proprietary model from Google; and \textit{Claude-Opus-4.8}~\cite{anthropic2026opus48}, a proprietary model from Anthropic.
These models have demonstrated strong code generation capabilities and have been widely adopted in recent studies~\cite{jukiewicz2026systematic,kuang2026reagent,tian2026refactoring,gao2025trae}.
All models are accessed through their official APIs.

Following prior work~\cite{he2026pgs}, we set the maximum number of refinement iterations (\textit{N}) to 5 for \tech{} and all iterative baselines. 
We also use consistent temperature settings across all studied techniques.
During the test generation phase, we set the temperature to 0.8 to encourage semantic diversity and improve the coverage of generated tests, particularly for edge cases. 
During the iterative test-driven code generation phase, we set the temperature to 0 to minimize performance variance introduced by sampling randomness and ensure the stability of the refinement process.
For Claude-Opus-4.8, which does not support custom temperature settings, we use its default sampling settings in both phases.
To further ensure a fair comparison, all techniques use the same execution environment.

\section{Results and Analysis}
\label{sec:results_and_analysis}

\subsection{RQ1: Effectiveness and Efficiency}
\label{subsec:rq1}

\begin{table*}[t!]
    \tabcolsep=1.0mm
    \centering
    \caption{Effectiveness and efficiency comparison in terms of Pass@1~(\textcolor{green}{$\uparrow$}), AvgPassRatio~(\textcolor{green}{$\uparrow$}), \#Input Tokens~(\textcolor{red}{$\downarrow$}), \#Output Tokens~(\textcolor{red}{$\downarrow$}), and \textnormal{\$}Cost~(\textcolor{red}{$\downarrow$}). APR is short for AvgPassRatio.}
    \label{tab:RQ1-effectiveness1}
    \normalsize

    \begin{adjustbox}{max width=\textwidth}
    \begin{NiceTabular}{llcccccccccc|ccc}
      \toprule
      \multirow{2}{*}{\textbf{LLM}}
      & \multirow{2}{*}{\textbf{Technique}}
      & \multicolumn{2}{c}{\textbf{APPS}}
      & \multicolumn{2}{c}{\textbf{CodeContests}}
      & \multicolumn{2}{c}{\textbf{LiveCodeBench}}
      & \multicolumn{2}{c}{\textbf{USACO}}
      & \multicolumn{2}{c}{\textbf{RepoExec}}
      & \multicolumn{2}{c}{\textbf{Tokens (K)}}
      & \multirow{2}{*}{\textbf{\shortstack{\$Cost}}} \\
      \cmidrule(lr){3-4}
      \cmidrule(lr){5-6}
      \cmidrule(lr){7-8}
      \cmidrule(lr){9-10}
      \cmidrule(lr){11-12}
      \cmidrule(lr){13-14}
      & & \textbf{Pass@1} & \textbf{APR}
        & \textbf{Pass@1} & \textbf{APR}
        & \textbf{Pass@1} & \textbf{APR}
        & \textbf{Pass@1} & \textbf{APR}
        & \textbf{Pass@1} & \textbf{APR} & \textbf{\#Input} & \textbf{\#Output} & \\
      \midrule

      \multirow{8}{*}{DeepSeek}
      & Base       & 59.00\% & 69.13\% & 33.33\% & 43.62\% & 44.00\% & 58.56\% & 50.49\% & 60.66\% & 27.04\% & 39.95\% & 1.15 & 0.58 & 0.001 \\
      & CodeT      & 69.00\% & 77.59\% & 39.39\% & 49.90\% & 49.14\% & 64.52\% & 52.44\% & 64.30\% & 34.65\% & 48.30\% & 35.45 & 54.85 & 0.036 \\
      & PBT-gen    & 71.00\% & 80.49\% & 41.82\% & 52.67\% & 49.71\% & 64.60\% & 55.05\% & 67.27\% & 39.15\% & 59.75\% & 37.92 & 31.47 & 0.023 \\
      & $\mu$FiX   & 73.00\% & 81.20\% & 44.85\% & 55.66\% & 50.29\% & 66.17\% & 54.07\% & 68.36\% & 30.42\% & 55.58\% & 20.08 & 17.78 & 0.013 \\
      & TGen       & 75.00\% & 83.62\% & 44.24\% & 53.71\% & 53.71\% & 67.91\% & 58.63\% & 69.22\% & 41.41\% & 70.38\% & 28.91 & 15.35 & 0.013 \\
      & AgentCoder & 73.00\% & 81.77\% & 47.27\% & 56.97\% & 52.57\% & 68.94\% & 57.00\% & 69.37\% & 45.35\% & 70.36\% & 23.72 & 21.87 & 0.016 \\
      & PGS        & 74.00\% & 82.35\% & 47.27\% & 57.54\% & 53.14\% & 65.30\% & 59.61\% & 70.11\% & 44.23\% & 67.40\% & 21.60 & 33.17 & 0.022 \\
      & \textbf{\textit{\tech{}}}
                   & \textbf{78.00\%} & \textbf{88.82\%}
                   & \textbf{51.52\%} & \textbf{66.46\%}
                   & \textbf{58.29\%} & \textbf{79.17\%}
                   & \textbf{67.43\%} & \textbf{79.91\%}
                   & \textbf{50.70\%} & \textbf{73.97\%}
                   & 37.85 & 25.33 & 0.020 \\
      \midrule

      \multirow{8}{*}{Gemini}
      & Base       & 46.00\% & 55.00\% & 26.06\% & 31.93\% & 33.14\% & 44.44\% & 24.10\% & 44.14\% & 21.41\% & 33.14\% & 1.15 & 0.52 & 0.001 \\
      & CodeT      & 49.00\% & 57.85\% & 27.88\% & 33.63\% & 34.86\% & 45.37\% & 24.43\% & 46.53\% & 23.38\% & 34.09\% & 30.46 & 59.31 & 0.039 \\
      & PBT-gen    & 50.00\% & 58.78\% & 26.67\% & 31.98\% & 34.86\% & 46.76\% & 27.04\% & 47.39\% & 24.79\% & 46.37\% & 39.01 & 22.02 & 0.018 \\
      & $\mu$FiX   & 52.00\% & 60.23\% & 30.30\% & 35.49\% & 36.57\% & 48.76\% & 27.04\% & 50.78\% & 27.61\% & 59.60\% & 13.97 & 11.37 & 0.008 \\
      & TGen       & 55.00\% & 63.39\% & 27.88\% & 33.43\% & 37.71\% & 49.41\% & 29.64\% & 51.17\% & 34.08\% & 62.86\% & 23.48 & 14.22 & 0.011 \\
      & AgentCoder & 52.00\% & 60.56\% & 31.52\% & 36.08\% & 37.14\% & 47.71\% & 28.34\% & 50.20\% & 37.75\% & 63.04\% & 34.19 & 16.59 & 0.014 \\
      & PGS        & 54.00\% & 63.24\% & 32.12\% & 37.43\% & 36.00\% & 47.30\% & 27.69\% & 48.82\% & 39.72\% & 50.90\% & 22.46 & 21.09 & 0.015 \\
      & \textbf{\textit{\tech{}}}
                   & \textbf{61.00\%} & \textbf{69.17\%}
                   & \textbf{38.18\%} & \textbf{44.20\%}
                   & \textbf{41.14\%} & \textbf{52.71\%}
                   & \textbf{36.48\%} & \textbf{63.10\%}
                   & \textbf{42.82\%} & \textbf{65.21\%}
                   & 36.51 & 20.60 & 0.017 \\
      \midrule

      \multirow{8}{*}{Claude}
      & Base       & 62.00\% & 69.73\% & 43.03\% & 54.11\% & 68.57\% & 80.37\% & 53.09\% & 69.67\% & 51.27\% & 63.48\% & 1.15 & 0.36 & 0.015 \\
      & CodeT      & 67.00\% & 74.00\% & 45.45\% & 57.00\% & 72.00\% & 83.60\% & 56.68\% & 75.23\% & 57.18\% & 67.72\% & 30.58 & 33.68 & 0.984 \\
      & PBT-gen    & 65.00\% & 73.56\% & 48.48\% & 58.61\% & 75.43\% & 85.93\% & 61.56\% & 76.00\% & 57.75\% & 69.44\% & 32.92 & 17.24 & 0.591 \\
      & $\mu$FiX   & 70.00\% & 78.10\% & 46.67\% & 58.50\% & 72.00\% & 82.42\% & 63.52\% & 81.67\% & 54.37\% & 65.02\% & 10.14 & 10.82 & 0.322 \\
      & TGen       & 68.00\% & 75.07\% & 53.33\% & 64.22\% & 72.57\% & 84.35\% & 60.59\% & 78.79\% & 63.66\% & 76.00\% & 19.91 & 11.61 & 0.385 \\
      & AgentCoder & 73.00\% & 81.89\% & 55.15\% & 66.28\% & 76.00\% & 87.23\% & 65.47\% & 81.52\% & 63.94\% & 76.33\% & 29.02 & 13.05 & 0.472 \\
      & PGS        & 70.00\% & 78.97\% & 51.52\% & 61.14\% & 77.71\% & 89.00\% & 65.80\% & 81.84\% & 64.79\% & 77.27\% & 23.19 & 16.73 & 0.536 \\
      & \textbf{\textit{\tech{}}}
                   & \textbf{77.00\%} & \textbf{85.83\%}
                   & \textbf{58.79\%} & \textbf{68.26\%}
                   & \textbf{81.71\%} & \textbf{92.48\%}
                   & \textbf{71.01\%} & \textbf{86.16\%}
                   & \textbf{68.17\%} & \textbf{80.33\%}
                   & 32.97 & 13.14 & 0.498 \\
      \bottomrule
    \end{NiceTabular}
    \end{adjustbox}
\end{table*}

\begin{table*}[t!]
    \tabcolsep=2.0mm
    \caption{Effectiveness and efficiency comparison on SWE-bench in terms of Pass@1~(\textcolor{green}{$\uparrow$}), AvgPassRatio~(\textcolor{green}{$\uparrow$}), \#Input Tokens~(\textcolor{red}{$\downarrow$}), \#Output Tokens~(\textcolor{red}{$\downarrow$}), and \textnormal{\$}Cost~(\textcolor{red}{$\downarrow$}).}
    \label{tab:RQ1-effectiveness2}
    \centering
    \normalsize

    \begin{adjustbox}{max width=\textwidth}
    \begin{NiceTabular}{lcccccc|ccc}
    \toprule
    \multirow{2}{*}{\textbf{Technique}}
    & \multicolumn{2}{c}{\textbf{DeepSeek}}
    & \multicolumn{2}{c}{\textbf{Gemini}}
    & \multicolumn{2}{c}{\textbf{Claude}}
    & \multicolumn{2}{c}{\textbf{Tokens (M)}}
    & \multirow{2}{*}{\shortstack{\textbf{\$Cost}}} \\
    \cmidrule(lr){2-3}
    \cmidrule(lr){4-5}
    \cmidrule(lr){6-7}
    \cmidrule(lr){8-9}
    & \textbf{Pass@1} & \textbf{AvgPassRatio}
    & \textbf{Pass@1} & \textbf{AvgPassRatio}
    & \textbf{Pass@1} & \textbf{AvgPassRatio}
    & \textbf{\#Input} & \textbf{\#Output} & \\
    \midrule

    Base
    & 48.00\% & 72.31\%
    & 32.00\% & 65.03\%
    & 73.00\% & 84.57\%
    & 1.12 & 0.02 & 0.416 \\

    Otter
    & 51.00\% & 76.36\%
    & 33.00\% & 67.64\%
    & 75.00\% & 87.30\%
    & 1.97 & 0.04 & 0.832 \\

    TDFlow
    & 54.00\% & 80.57\%
    & 35.00\% & 69.90\%
    & 77.00\% & 85.92\%
    & 4.70 & 0.07 & 1.539 \\

    SWE-Doctor
    & 55.00\% & 79.44\%
    & 33.00\% & 67.16\%
    & 77.00\% & 86.13\%
    & 1.88 & 0.03 & 0.647 \\

    \textbf{\tech{}}
    & \textbf{57.00\%} & \textbf{81.72\%}
    & \textbf{39.00\%} & \textbf{70.95\%}
    & \textbf{81.00\%} & \textbf{90.26\%}
    & 2.24 & 0.03 & 0.791 \\
    \bottomrule
    \end{NiceTabular}
    \end{adjustbox}
    \vspace{-5mm}
\end{table*}

\subsubsection{Process}
RQ1 aims to evaluate the effectiveness and efficiency of \tech{} for code generation and systematically compare it with existing test-driven code generation techniques. 
We conduct experiments using three representative LLMs (DeepSeek, Gemini, and Claude) across six code generation benchmarks (APPS, CodeContests, LiveCodeBench, USACO, RepoExec, and SWE-bench). 
We compare \tech{} against nine representative test-driven techniques (CodeT, PBT-gen, $\mu$FiX, TGen, AgentCoder, PGS, Otter, TDFlow, and SWE-Doctor). 
In addition, we include a Base Agent that does not employ any additional test-driven mechanisms to quantify the overall impact of test-driven strategies on code generation performance.
We evaluate the compared techniques along two dimensions, i.e., code generation effectiveness and code generation efficiency. 
Effectiveness is measured using two code correctness metrics, \textit{Pass@1} and \textit{AvgPassRatio}, while efficiency is assessed using three resource consumption metrics (\textit{\#Input Tokens}, \textit{\#Output Tokens}, and \textit{\$Cost}).

\subsubsection{Results}

Tables~\ref{tab:RQ1-effectiveness1} and~\ref{tab:RQ1-effectiveness2} report the code generation effectiveness and efficiency of different test-driven techniques across the three LLMs and six benchmarks.

\noindent
\textbf{Code Generation Effectiveness.} 
The results show that all test-driven techniques outperform the Base Agent in terms of code generation correctness. 
Specifically, compared with the Base Agent, test-driven techniques, including \tech{}, achieve average relative improvements of 3.92\%$\sim$33.15\% in \textit{Pass@1} and 4.23\%$\sim$28.74\% in \textit{AvgPassRatio}.
These improvements suggest that incorporating tests into the code generation process provides additional behavioral constraints and execution-based feedback, helping LLMs generate more correct code. 
This finding supports the effectiveness of test-driven strategies in improving agent-based code generation and motivates the design of \tech{}.
Notably, \tech{} consistently achieves the best results on both \textit{Pass@1} and \textit{AvgPassRatio} across all 18 experimental settings (3 LLMs $\times$ 6 benchmarks). 
Compared with the nine baselines, \tech{} achieves average relative improvements of 6.63\%$\sim$25.59\% in \textit{Pass@1} and 2.77\%$\sim$24.57\% in \textit{AvgPassRatio}.
These results demonstrate that the effectiveness of \tech{} is consistent across different LLMs and benchmarks, rather than being limited to a particular model or task.

To further examine the complementarity of different techniques in solving individual programming tasks, we analyze the tasks uniquely solved by each approach. 
Across the 18 experimental settings, \tech{} uniquely solves 31 tasks, substantially more than the compared techniques, which uniquely solve 0$\sim$17 tasks.
This result indicates that \tech{} can solve certain tasks that remain challenging for existing test-driven approaches, suggesting that its effectiveness extends beyond aggregate performance improvements. 
Furthermore, the two-sided exact \textit{Wilcoxon signed-rank}~\cite{wilcoxon1963critical} tests on paired aggregate scores from matched model--benchmark settings at a significance level of $\alpha = 0.05$ yield $p < 6.11 \times 10^{-5}$ when comparing \tech{} with each compared technique in Table~\ref{tab:RQ1-effectiveness1}, providing statistical evidence that the observed improvements are unlikely to be attributable to random variation.

\noindent
\textbf{Code Generation Efficiency.} 
We further investigate the resource consumption of different test-driven techniques. 
As shown in Tables~\ref{tab:RQ1-effectiveness1} and~\ref{tab:RQ1-effectiveness2}, all test-driven techniques incur higher token consumption and monetary costs than the Base Agent. 
This increase is expected because test-driven approaches introduce additional operations, such as test generation, candidate sampling, and iterative refinement. 
Thus, test-driven techniques generally trade additional computational resources for improved code correctness.
We next compare the resource consumption of \tech{} with that of the nine compared techniques.
Across the evaluated settings, the compared techniques exhibit average \textit{\#Input Tokens}, \textit{\#Output Tokens}, and \textit{\$Cost} values ranging from 14.73K$\sim$4.70M, 13.32K$\sim$70.00K, and \$0.114$\sim$\$1.539, respectively.
In comparison, \tech{} incurs 403.15K \textit{\#Input Tokens}, 21.41K \textit{\#Output Tokens}, and a \textit{\$Cost} of \$0.280.
These results indicate that although \tech{} does not achieve the lowest resource consumption across all efficiency metrics, its overhead remains within a reasonable range relative to its effectiveness gains.
Importantly, resource consumption should not be evaluated independently of code generation correctness. 
Reducing token usage or costs does not necessarily translate into higher end-to-end development efficiency, particularly when less reliable generated code incurs additional costs for debugging and repair. 
In this context, \tech{} achieves the best code generation effectiveness across all 18 experimental settings without incurring disproportionate resource overhead, suggesting that \tech{} provides a favorable balance between code correctness and resource consumption.

\begin{tcolorbox}\textbf{RQ1 Summary:}
\tech{} substantially improves LLM-based code generation effectiveness while maintaining reasonable efficiency. 
Compared with the nine test-driven techniques, \tech{} achieves the best \textit{Pass@1} and \textit{AvgPassRatio} across all 18 subjects, with average improvements of 14.18\% and 11.63\%, respectively.
\end{tcolorbox}

\subsection{RQ2: Contribution of Main Components}
\label{subsec:rq2}

\subsubsection{Variants}
\tech{} consists of three main components: Diverse Test Generation, Reliable Test Curation, and Test-Centric Code Generation. 
To investigate the contributions of these components and their key internal strategies, we construct eight ablation variants, each of which removes or replaces a specific mechanism.
For Diverse Test Generation, we design four variants: \textbf{\tech{}$_{woUT}$} and \textbf{\tech{}$_{woPT}$} remove unit tests and property-based tests, respectively, to assess the contributions of these two complementary test types to overall code generation effectiveness; 
\textbf{\tech{}$_{woTS}$} removes the test-space partitioning strategy used for unit test generation, while \textbf{\tech{}$_{woPK}$} removes the property knowledge base used for property-based test generation.
For Reliable Test Curation, we introduce \textbf{\tech{}$_{woRTC}$}, which replaces the original test selection mechanism (i.e., execution-based cross-validation) with random selection while keeping the number of selected tests identical to that of the full \tech{}. 
For Test-Centric Code Generation, we design three variants: \textbf{\tech{}$_{woRU}$} withholds the curated tests from the code agent during requirement understanding while retaining their use in code verification and fault repair; \textbf{\tech{}$_{woCV}$} replaces the fine-grained verification feedback collected during code verification with binary execution outcomes (i.e., pass or fail); \textbf{\tech{}$_{woFR}$} replaces our test-driven fault repair strategy with a repair process based on raw test execution logs.
All experiments use the same LLMs, benchmarks, effectiveness metrics, and other experimental settings as those in RQ1.

\begin{table*}[htbp]
    \tabcolsep=1.05mm
    \centering
    \caption{Effectiveness comparison between \textnormal{\tech{}} and its ablation variants in terms of Pass@1~(\textcolor{green}{$\uparrow$}) and AvgPassRatio (\textcolor{green}{$\uparrow$}). APR is short for AvgPassRatio.}
    \label{tab:ablation_study}
    \normalsize
    
    \begin{adjustbox}{max width=\textwidth}
    \begin{tabular}{lcccccccccccc}
      \toprule
      \multirow{2}{*}{\textbf{Technique}}
      & \multicolumn{2}{c}{\textbf{APPS}}
      & \multicolumn{2}{c}{\textbf{CodeContests}}
      & \multicolumn{2}{c}{\textbf{LiveCodeBench}}
      & \multicolumn{2}{c}{\textbf{USACO}}
      & \multicolumn{2}{c}{\textbf{RepoExec}}
      & \multicolumn{2}{c}{\textbf{SWE-bench}} \\
      \cmidrule(lr){2-3}
      \cmidrule(lr){4-5}
      \cmidrule(lr){6-7}
      \cmidrule(lr){8-9}
      \cmidrule(lr){10-11}
      \cmidrule(lr){12-13}
      & \textbf{Pass@1} & \textbf{APR}
        & \textbf{Pass@1} & \textbf{APR}
        & \textbf{Pass@1} & \textbf{APR}
        & \textbf{Pass@1} & \textbf{APR}
        & \textbf{Pass@1} & \textbf{APR}
        & \textbf{Pass@1} & \textbf{APR} \\
      \midrule

      \rowcolor{gray!30}[0pt][0pt]
      \multicolumn{13}{c}{\framecolorbox{gray!30}{gray!30}{\textbf{DeepSeek}}} \\[2pt] \hdashline \\[-7pt]
      Base & 59.00\% & 69.13\% & 33.33\% & 43.62\% & 44.00\% & 58.56\% & 50.49\% & 60.66\% & 27.04\% & 39.95\% & 48.00\% & 72.31\% \\
      \tech{}$_{woUT}$ & 72.00\% & 81.48\% & 46.06\% & 56.24\% & 51.43\% & 66.64\% & 58.63\% & 68.88\% & 43.66\% & 68.43\% & 54.00\% & 78.47\% \\
      \tech{}$_{woPT}$ & 75.00\% & 84.15\% & 48.48\% & 59.60\% & 51.43\% & 67.20\% & 59.28\% & 72.41\% & 47.04\% & 68.30\% & 53.00\% & 76.46\% \\
      \tech{}$_{woTS}$  & 77.00\% & 85.21\% & 49.09\% & 62.00\% & 56.00\% & 72.51\% & 65.80\% & 76.78\% & 50.14\% & 73.47\% & 55.00\% & 80.40\% \\
      \tech{}$_{woPK}$ & 76.00\% & 88.33\% & 50.91\% & 63.32\% & 56.00\% & 70.51\% & 65.80\% & 75.82\% & 48.17\% & 73.02\% & 56.00\% & 80.84\% \\
      \tech{}$_{woRTC}$ & 77.00\% & 86.08\% & 48.48\% & 59.03\% & 55.43\% & 70.88\% & 63.52\% & 75.21\% & 49.58\% & 71.62\% & 55.00\% & 78.92\% \\
      \tech{}$_{woRU}$ & 77.00\% & 85.35\% & 50.30\% & 61.10\% & 54.86\% & 71.72\% & 64.17\% & 74.42\% & 48.17\% & 70.71\% & 56.00\% & 79.88\% \\
      \tech{}$_{woCV}$  & 77.00\% & 86.42\% & 50.91\% & 61.92\% & 55.43\% & 72.72\% & 63.19\% & 73.51\% & 48.17\% & 69.95\% & 56.00\% & 80.80\% \\
      \tech{}$_{woFR}$ & 76.00\% & 85.48\% & 49.09\% & 59.20\% & 53.71\% & 68.73\% & 61.89\% & 73.66\% & 47.89\% & 68.62\% & 56.00\% & 79.89\% \\
      \textbf{\textit{\tech{}}}
        & \textbf{78.00\%} & \textbf{88.82\%}
        & \textbf{51.52\%} & \textbf{66.46\%}
        & \textbf{58.29\%} & \textbf{79.17\%}
        & \textbf{67.43\%} & \textbf{79.91\%}
        & \textbf{50.70\%} & \textbf{73.97\%}
        & \textbf{57.00\%} & \textbf{81.72\%} \\
      \midrule

      \rowcolor{gray!30}[0pt][0pt]
      \multicolumn{13}{c}{\framecolorbox{gray!30}{gray!30}{\textbf{Gemini}}} \\[2pt] \hdashline \\[-7pt]
      Base & 46.00\% & 55.00\% & 26.06\% & 31.93\% & 33.14\% & 44.44\% & 24.10\% & 44.14\% & 21.41\% & 33.14\% & 32.00\% & 65.03\% \\
      \tech{}$_{woUT}$ & 51.00\% & 59.10\% & 32.12\% & 37.60\% & 35.43\% & 46.58\% & 28.66\% & 49.92\% & 36.06\% & 58.44\% & 35.00\% & 66.80\% \\
      \tech{}$_{woPT}$ & 56.00\% & 64.54\% & 33.94\% & 39.73\% & 38.29\% & 48.29\% & 29.97\% & 51.94\% & 40.85\% & 62.63\% & 36.00\% & 65.73\% \\
      \tech{}$_{woTS}$  & 58.00\% & 68.68\% & 37.58\% & 42.75\% & 40.57\% & 50.96\% & 35.50\% & 57.69\% & 41.41\% & 64.88\% & 38.00\% & 69.20\% \\
      \tech{}$_{woPK}$ & 60.00\% & 68.90\% & 36.97\% & 43.90\% & 40.00\% & 51.50\% & 34.85\% & 55.20\% & 42.25\% & 63.40\% & 37.00\% & 67.66\% \\
      \tech{}$_{woRTC}$ & 57.00\% & 65.51\% & 33.94\% & 39.51\% & 38.29\% & 50.07\% & 33.22\% & 56.74\% & 41.41\% & 65.16\% & 37.00\% & 68.12\% \\
      \tech{}$_{woRU}$ & 58.00\% & 65.66\% & 35.76\% & 40.85\% & 38.86\% & 49.57\% & 33.88\% & 56.91\% & 39.72\% & 63.28\% & 38.00\% & 69.03\% \\
      \tech{}$_{woCV}$  & 58.00\% & 67.41\% & 36.97\% & 42.42\% & 39.43\% & 50.29\% & 33.88\% & 57.95\% & 39.44\% & 60.53\% & 38.00\% & 70.92\% \\
      \tech{}$_{woFR}$ & 56.00\% & 64.16\% & 33.33\% & 38.46\% & 39.43\% & 49.38\% & 30.94\% & 53.52\% & 37.75\% & 60.06\% & 38.00\% & 69.50\% \\
      \textbf{\textit{\tech{}}}
        & \textbf{61.00\%} & \textbf{69.17\%}
        & \textbf{38.18\%} & \textbf{44.20\%}
        & \textbf{41.14\%} & \textbf{52.71\%}
        & \textbf{36.48\%} & \textbf{63.10\%}
        & \textbf{42.82\%} & \textbf{65.21\%}
        & \textbf{39.00\%} & \textbf{70.95\%} \\
      \midrule

      \rowcolor{gray!30}[0pt][0pt]
      \multicolumn{13}{c}{\framecolorbox{gray!30}{gray!30}{\textbf{Claude}}} \\[2pt] \hdashline \\[-7pt]
      Base & 62.00\% & 69.73\% & 43.03\% & 54.11\% & 68.57\% & 80.37\% & 53.09\% & 69.67\% & 51.27\% & 63.48\% & 73.00\% & 84.57\%  \\
      \tech{}$_{woUT}$ & 72.00\% & 79.08\% & 55.15\% & 66.07\% & 77.71\% & 84.89\% & 65.15\% & 80.36\% & 63.38\% & 75.30\% & 77.00\% & 85.52\% \\
      \tech{}$_{woPT}$ & 74.00\% & 82.39\% & 56.97\% & 66.62\% & 77.14\% & 89.07\% & 66.12\% & 81.14\% & 63.94\% & 76.00\% & 78.00\% & 86.25\% \\
      \tech{}$_{woTS}$  & 76.00\% & 83.11\% & 58.18\% & 68.10\% & 78.86\% & 91.42\% & 68.73\% & 84.12\% & 66.20\% & 79.30\% & 80.00\% & 87.94\% \\
      \tech{}$_{woPK}$ & 75.00\% & 83.50\% & 55.76\% & 66.70\% & 80.57\% & 92.46\% & 70.03\% & 85.30\% & 65.63\% & 78.10\% & 79.00\% & 87.03\% \\
      \tech{}$_{woRTC}$ & 75.00\% & 83.55\% & 55.76\% & 66.69\% & 78.29\% & 89.33\% & 67.43\% & 82.13\% & 66.76\% & 78.30\% & 80.00\% & 87.56\% \\
      \tech{}$_{woRU}$ & 76.00\% & 85.19\% & 55.76\% & 66.72\% & 78.29\% & 90.51\% & 68.08\% & 84.56\% & 66.48\% & 77.99\% & 80.00\% & 86.36\% \\
      \tech{}$_{woCV}$  & 76.00\% & 84.70\% & 56.97\% & 66.18\% & 78.29\% & 91.10\% & 70.03\% & 85.33\% & 65.35\% & 77.30\% & 79.00\% & 87.47\% \\
      \tech{}$_{woFR}$ & 75.00\% & 83.92\% & 55.76\% & 66.41\% & 76.00\% & 86.55\% & 66.78\% & 82.11\% & 62.54\% & 75.10\% & 77.00\% & 86.18\% \\
      \textbf{\textit{\tech{}}}
        & \textbf{77.00\%} & \textbf{85.83\%}
        & \textbf{58.79\%} & \textbf{68.26\%}
        & \textbf{81.71\%} & \textbf{92.48\%}
        & \textbf{71.01\%} & \textbf{86.16\%}
        & \textbf{68.17\%} & \textbf{80.33\%}
        & \textbf{81.00\%} & \textbf{90.26\%} \\

      \bottomrule
    \end{tabular}
    \end{adjustbox}
    \vspace{-5mm}
\end{table*}

\subsubsection{Results}
Table~\ref{tab:ablation_study} presents the code generation effectiveness of \tech{} and its eight ablation variants across different LLMs and benchmarks. 
First, the full \tech{} consistently outperforms all eight variants in code generation correctness across all 18 experimental settings (3 LLMs $\times$ 6 benchmarks). 
Specifically, compared with the ablation variants, \tech{} achieves relative improvements of 2.63\%$\sim$10.98\% in \textit{Pass@1} and 3.10\%$\sim$10.66\% in \textit{AvgPassRatio}, respectively.
These results demonstrate that all three main components and their key internal strategies contribute to the overall effectiveness of test-driven code generation. 

A further comparison among the ablation variants reveals that \tech{}$_{woUT}$ and \tech{}$_{woPT}$ exhibit the most substantial performance degradation. 
Compared with the full \tech{}, removing unit tests leads to average relative decreases of 9.89\% and 9.63\% in \textit{Pass@1} and \textit{AvgPassRatio}, respectively, while removing property-based tests results in corresponding decreases of 6.97\% and 7.19\%.
These findings support the value of combining unit tests and property-based tests within \tech{}.
Unit tests specify expected program behavior through concrete input-output examples, whereas property-based tests impose general properties and invariants that constrain behavior over a broader input space. 
Removing either test dimension weakens the behavioral constraints and verification feedback available to subsequent code generation. 
Moreover, it disables the execution-based cross-validation mechanism in the Reliable Test Curation component, which relies on interactions between the two test dimensions. 
These effects jointly contribute to the observed performance degradation.

For \tech{}$_{woTS}$ and \tech{}$_{woPK}$, removing the test-space partitioning strategy or the property knowledge base results in \textit{Pass@1} decreases of 2.57\% and 2.77\%, respectively, alongside \textit{AvgPassRatio} reductions of 3.00\% and 3.23\%.
These results highlight the importance of promoting test diversity and coverage in both unit test and property-based test generation, thereby providing more comprehensive testing evidence for subsequent code generation.

For \tech{}$_{woRTC}$, the results show that it underperforms the full \tech{} despite retaining the same number of tests.
Specifically, the full \tech{} achieves relative improvements of 4.55\% in average \textit{Pass@1} and 5.05\% in average \textit{AvgPassRatio} over this variant.
These results support the use of cross-type execution consistency as a heuristic signal for selecting tests that guide subsequent code generation and repair.
Complementing this comparison with random selection, RQ3 (Section~\ref{subsec:rq3}) further evaluates the adaptive selection strategy against fixed selection sizes, examining the effect of how many tests are retained.

For \tech{}$_{woRU}$, removing test guidance during requirement understanding leads to average relative decreases of 3.77\% in \textit{Pass@1} and 4.40\% in \textit{AvgPassRatio} compared with the full \tech{}. 
These results support the value of using curated tests to clarify behavioral constraints before code generation. 
The results for \tech{}$_{woCV}$ further demonstrate the importance of fine-grained test feedback. 
Replacing detailed test reports with binary pass-or-fail signals degrades code generation performance. 
Fine-grained reports provide informative evidence, including discrepancies between expected and actual outputs, exception details, and runtime traces. 
Such information helps the agent better understand observed program behavior, localize potential defects, and formulate targeted repairs. 
Similarly, \tech{}$_{woFR}$ performs worse than the full \tech{} in terms of code generation effectiveness, indicating that our test-driven fault repair strategy provides additional benefits beyond repair based on raw test execution logs. 
By leveraging structured test feedback to guide fault localization and repair, this strategy further improves the quality of generated code.

Furthermore, the two-sided exact \textit{Wilcoxon signed-rank}~\cite{wilcoxon1963critical} tests on 18 paired aggregate scores from matched model--benchmark settings at a significance level of $\alpha=0.05$ yield $p \approx 7.63 \times 10^{-6}$ for all eight variants on both metrics, indicating that the full \tech{} significantly outperforms its ablation variants in both \textit{Pass@1} and \textit{AvgPassRatio}.
These statistical results provide further evidence that the individual components and their internal strategies jointly contribute to the overall performance gains.
Finally, all eight ablation variants still generally outperform the Base Agent.
Specifically, compared with the Base Agent, the variants achieve relative improvements of 19.98\%$\sim$29.73\% in \textit{Pass@1} and 16.34\%$\sim$24.88\% in \textit{AvgPassRatio}, respectively.
This suggests that the mechanisms retained in each variant continue to provide meaningful benefits over code generation without additional test-driven mechanisms. 
By integrating these complementary mechanisms, \tech{} achieves further improvements in code generation effectiveness.

\begin{tcolorbox}\textbf{RQ2 Summary:}
All three main components and their key internal strategies contribute to the overall code generation effectiveness of \tech{}. 
Among the evaluated variants, those removing either test type exhibit the largest performance losses (9.89\% decrease in \textit{Pass@1}), highlighting the value of combining unit tests and property-based tests within \tech{}.
\end{tcolorbox}

\subsection{RQ3: Influence of Hyperparameters}
\label{subsec:rq3} 

\subsubsection{Setup} 
RQ3 investigates the effects of two key hyperparameters on the code generation effectiveness of \tech{}.
First, \textbf{the number of repair iterations} ($N$) is a key hyperparameter of the Test-Centric Code Generation component and influences the performance of iterative test-driven code generation techniques. 
In our main experiments, we consistently set $N$ to 5 across all iterative techniques. 
To investigate the effect of this hyperparameter, we vary $N$ from 1 to 10 and evaluate its impact on \tech{} and five iterative baselines (i.e., TGen, AgentCoder, PGS, Otter, and TDFlow).
Second, \textbf{the number of selected tests} ($T$) is a key hyperparameter of the Reliable Test Curation component and determines how many unit tests and property-based tests are retained to guide subsequent code generation. 
In our default configuration, \tech{} generates 50 tests including both unit tests and property-based tests, then applies an adaptive thresholding strategy to select reliable tests dynamically. 
To investigate the effect of using a fixed number of selected tests, we vary $T$ over $\{1, 3, 6, 10, 20, 30, 40, 50\}$ and evaluate how the number of selected tests affects code generation effectiveness.
All experiments use the same LLMs, benchmarks, effectiveness metrics, and other experimental settings as those in RQ1.

\subsubsection{Results} 
\begin{figure*}[t!] 
    \centering 
    \includegraphics[width=\textwidth]{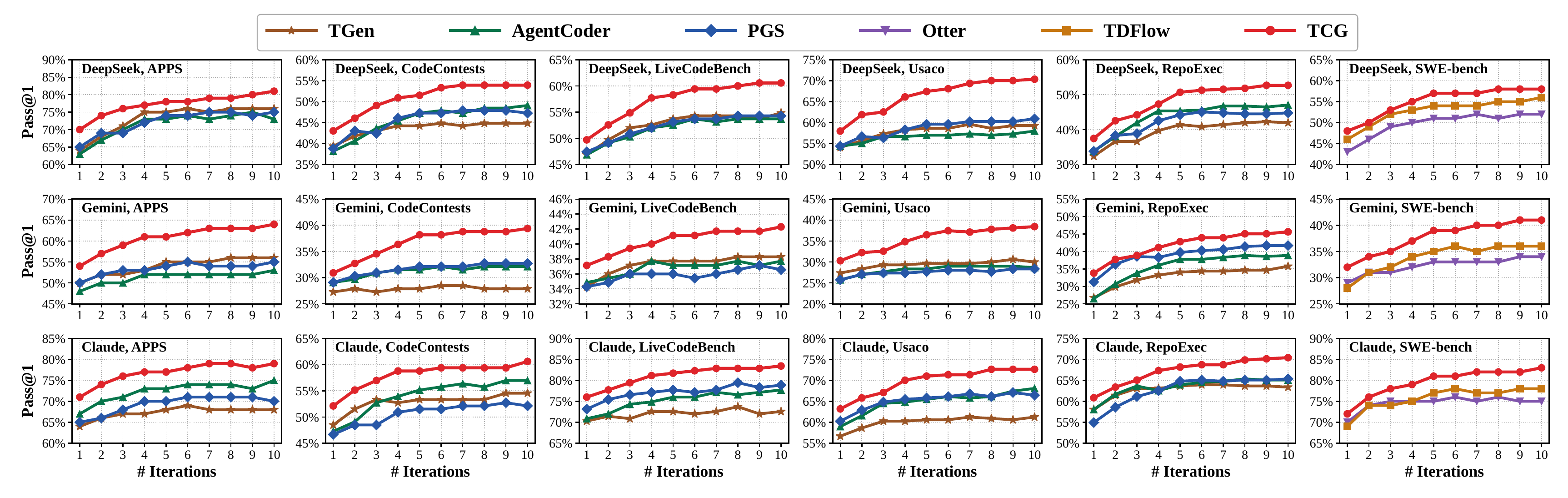} 
    \vspace{-5mm} 
    \caption{Influence of the maximum number of repair iterations in terms of Pass@1 (\textcolor{green}{$\uparrow$})} 
    \label{fig:iteration} 
\end{figure*}

Figure~\ref{fig:iteration} and Table~\ref{tab:hyperparameter} show the influence of the number of repair iterations and the number of selected tests on code generation effectiveness.

\noindent
\textbf{Number of Repair Iterations.} Figure~\ref{fig:iteration} illustrates the effects of the number of repair iterations ($N$) on the code generation effectiveness (\textit{Pass@1}) of \tech{} and the evaluated iterative baselines. 
The corresponding results for \textit{AvgPassRatio} are available on our project homepage~\cite{tcg_page}.
Overall, increasing the number of repair iterations generally improves both \textit{Pass@1} and \textit{AvgPassRatio} across all evaluated techniques, although the marginal gains diminish in later iterations. 
Notably, \tech{} consistently achieves the best overall performance across all evaluated iteration budgets. Specifically, compared with the iterative baselines, \tech{} improves \textit{Pass@1} by 6.11\%$\sim$9.55\% and \textit{AvgPassRatio} by 5.31\%$\sim$8.26\%, respectively.
These results demonstrate that \tech{} maintains a consistent performance advantage under different iteration budgets.

Furthermore, \tech{} benefits more substantially from additional repair iterations than all iterative baselines. 
Specifically, when $N$ increases from 1 to 10, \tech{} achieves average relative improvements of 19.24\% in \textit{Pass@1} and 14.26\% in \textit{AvgPassRatio}, whereas the corresponding improvements for the baselines range from 12.11\% to 18.88\% and from 9.22\% to 12.53\%, respectively.
This finding suggests that \tech{} makes more effective use of additional repair iterations to improve code generation effectiveness. 
Investigating the effects of larger iteration budgets remains an interesting direction for future work.
Finally, the two-sided exact \textit{Wilcoxon signed-rank}~\cite{wilcoxon1963critical} tests on paired aggregate scores from matched evaluation settings at a significance level of $\alpha = 0.05$ yield $p < 1.93 \times 10^{-4}$, indicating that \tech{} significantly outperforms all evaluated iterative baselines across different settings.

\begin{table*}[t]
  \centering
  \caption{Influence of different numbers of selected
  tests in terms of Pass@1~(\textcolor{green}{$\uparrow$}) and AvgPassRatio (\textcolor{green}{$\uparrow$}).}
  \label{tab:hyperparameter}
  \renewcommand{\arraystretch}{1.2}
  \setlength{\tabcolsep}{3.0pt}

  \resizebox{\textwidth}{!}{
    \begin{NiceTabular}{lcccccccc|cccccccc}
      \toprule
      \multirow{2}{*}{\textbf{Benchmark}}
      & \multicolumn{8}{c}{\textbf{Pass@1}}
      & \multicolumn{8}{c}{\textbf{AvgPassRatio}} \\
      \cmidrule(lr){2-9}
      \cmidrule(lr){10-17}
      & \textbf{T=1} & \textbf{T=3} & \textbf{T=6} & \textbf{T=10}
      & \textbf{T=20} & \textbf{T=30} & \textbf{T=40} & \textbf{T=50}
      & \textbf{T=1} & \textbf{T=3} & \textbf{T=6} & \textbf{T=10}
      & \textbf{T=20} & \textbf{T=30} & \textbf{T=40} & \textbf{T=50} \\
      \midrule

      APPS
      & 62.33\% & 65.67\% & 66.00\% & 67.67\%
      & \textbf{69.00\%} & 65.67\% & 65.33\% & 64.33\%
      & 70.44\% & 74.26\% & 74.78\% & 76.59\%
      & \textbf{78.43\%} & 74.35\% & 74.07\% & 73.02\% \\

      CodeContests
      & 42.83\% & 46.87\% & \textbf{47.47\%} & 46.46\%
      & 46.46\% & 46.06\% & 46.26\% & 45.25\%
      & 50.51\% & 55.29\% & \textbf{56.33\%} & 54.96\%
      & 55.03\% & 55.65\% & 54.35\% & 53.41\% \\

      LiveCodeBench
      & 54.86\% & 56.57\% & 55.24\% & \textbf{58.86\%}
      & 56.95\% & 55.81\% & 54.86\% & 55.43\%
      & 68.56\% & 71.32\% & 69.14\% & \textbf{73.62\%}
      & 71.25\% & 70.31\% & 68.91\% & 69.62\% \\

      USACO
      & 53.75\% & \textbf{55.59\%} & 54.94\% & 53.96\%
      & 53.96\% & 54.18\% & 53.31\% & 53.64\%
      & 69.96\% & \textbf{72.76\%} & 71.60\% & 70.26\%
      & 69.89\% & 69.50\% & 69.75\% & 69.53\% \\

      RepoExec
      & 44.41\% & 47.89\% & 50.99\% & 50.52\%
      & \textbf{51.08\%} & 49.11\% & 49.20\% & 48.64\%
      & 60.48\% & 64.04\% & 69.13\% & 68.74\%
      & \textbf{69.34\%} & 66.91\% & 66.55\% & 66.24\% \\

      SWE-bench
      & 52.00\% & 54.00\% & 54.33\% & \textbf{56.67\%}
      & 56.33\% & 55.33\% & 54.67\% & 53.33\%
      & 71.83\% & 75.05\% & 75.68\% & \textbf{78.73\%}
      & 78.17\% & 76.98\% & 75.75\% & 74.40\% \\

      \midrule
      \textbf{Average}
      & 51.70\% & 54.43\% & 54.83\% & \textbf{55.69\%}
      & 55.63\% & 54.36\% & 53.94\% & 53.44\%
      & 65.30\% & 68.79\% & 69.44\% & \textbf{70.48\%}
      & 70.35\% & 68.95\% & 68.23\% & 67.70\% \\

      \bottomrule
    \end{NiceTabular}
  }
  \vspace{-5mm}
\end{table*}

\noindent
\textbf{Number of Selected Tests.} 
Table~\ref{tab:hyperparameter} presents the effects of the number of selected tests ($T$) on the code generation effectiveness of \tech{}. 
Overall, performance exhibits an inverted U-shaped trend as $T$ increases: code generation effectiveness initially improves but subsequently declines. 
Specifically, increasing $T$ from 1 to 10 raises the average \textit{Pass@1} from 51.70\% to 55.69\% and \textit{AvgPassRatio} from 65.30\% to 70.48\%, with both metrics reaching their highest average values at $T$ = 10. 
Further increasing the number of selected tests reduces performance, with \textit{Pass@1} and \textit{AvgPassRatio} declining to 53.44\% and 67.70\%, respectively, at $T$ = 50. 
Nevertheless, both metrics remain higher than those obtained with a single selected test.
These results indicate that increasing the number of LLM-generated tests does not necessarily improve code generation effectiveness. 
This may be attributable to LLM-generated tests often contain low-quality or incorrect cases, whose feedback can mislead subsequent code generation and repair. 
Including more such tests may therefore introduce noise rather than provide additional useful behavioral constraints.

Moreover, the optimal number of selected tests varies across benchmarks, and no single fixed value achieves the best performance across all benchmarks. 
For example, the optimal values of $T$ for \textit{Pass@1} are 3 for USACO, 6 for CodeContests, 10 for both LiveCodeBench and SWE-bench, and 20 for both APPS and RepoExec. 
These findings suggest that the optimal test set size depends on the characteristics of individual tasks and benchmarks. 
Consequently, a globally fixed number of selected tests is unlikely to consistently deliver optimal performance across diverse code generation scenarios. 
This observation supports the design of \tech{}, which adaptively determines the number of selected tests based on the distribution of test confidence scores rather than relying on a predefined fixed value.
Notably, with its adaptive test selection strategy, \tech{} achieves an average \textit{Pass@1} of 58.85\% and an \textit{AvgPassRatio} of 74.37\% across three LLMs and six benchmarks. 
These results exceed those obtained using the best fixed test count by 5.67\% and 5.52\%, respectively. 
This improvement can be attributed to \tech{}'s ability to determine a suitable test set size for each individual problem, rather than imposing the same number of selected tests across an entire benchmark. 
The results therefore demonstrate the benefit of adapting test selection to task-specific confidence distributions.

\begin{tcolorbox}\textbf{RQ3 Summary:}
Increasing $N$ generally improves the effectiveness of all iterative techniques, with \tech{} achieving both the best overall performance (60.91\% in \textit{Pass@1}) and the largest gains from additional iterations.
Meanwhile, no fixed $T$ consistently achieves optimal performance across all benchmarks, supporting the adaptive test selection strategy in \tech{}.
\end{tcolorbox}

\subsection{RQ4: Test Quality Analysis}
\label{subsec:rq4}

\begin{table}[t!]
    \caption{Comparison of different techniques in terms of Test Accuracy~(\textcolor{green}{$\uparrow$}) and Test Coverage~(\textcolor{green}{$\uparrow$}) across different LLMs on USACO and SWE-bench.}
    \label{tab:accuracy_coverage}
    \centering
    \setlength{\tabcolsep}{2.3mm}
    \renewcommand{\arraystretch}{1.15}
    \normalsize
    \begin{adjustbox}{max width=\linewidth}
    \begin{tabular}{lcccccc}
    \toprule
    \multirow{2}{*}{\textbf{Approach}}
    & \multicolumn{2}{c}{\textbf{DeepSeek}}
    & \multicolumn{2}{c}{\textbf{Gemini}}
    & \multicolumn{2}{c}{\textbf{Claude}} \\
    \cmidrule(lr){2-3} \cmidrule(lr){4-5} \cmidrule(lr){6-7}
    & \textbf{Accuracy} & \textbf{Coverage}
    & \textbf{Accuracy} & \textbf{Coverage}
    & \textbf{Accuracy} & \textbf{Coverage} \\
    \midrule
    \rowcolor{gray!30}[0pt][0pt]
    \multicolumn{7}{c}{\framecolorbox{gray!30}{gray!30}{\textbf{USACO}}} \\[2pt] \hdashline \\[-7pt]
    CodeT
    & 50.96\% & 80.65\%
    & 49.97\% & 80.97\%
    & 58.24\% & 84.46\% \\
    PBT-gen
    & 61.24\% & 86.89\%
    & 59.47\% & 82.61\%
    & 71.13\% & 85.85\% \\
    AgentCoder
    & 55.07\% & 84.59\%
    & 53.26\% & 82.82\%
    & 67.58\% & 87.37\% \\
    PGS
    & 64.75\% & 87.95\%
    & 61.75\% & 85.90\%
    & 75.57\% & 90.10\% \\
    \textbf{\tech{}}
    & \textbf{77.12\%} & \textbf{90.46\%}
    & \textbf{73.86\%} & \textbf{89.17\%}
    & \textbf{85.70\%} & \textbf{91.57\%} \\
    \midrule
    \rowcolor{gray!30}[0pt][0pt]
    \multicolumn{7}{c}{\framecolorbox{gray!30}{gray!30}{\textbf{SWE-bench}}} \\[2pt] \hdashline \\[-7pt]
    Otter
    & 62.27\% & 77.97\%
    & 52.43\% & 70.11\%
    & 80.26\% & 87.50\% \\
    TDFlow
    & 60.12\% & 79.06\%
    & 49.42\% & 68.14\%
    & 76.84\% & 85.81\% \\
    SWE-Doctor
    & 63.53\% & 82.66\%
    & 53.34\% & 71.51\%
    & 83.15\% & 90.13\% \\
    \textbf{\tech{}}
    & \textbf{73.35\%} & \textbf{86.39\%}
    & \textbf{71.16\%} & \textbf{79.63\%}
    & \textbf{87.52\%} & \textbf{93.97\%} \\
    \bottomrule
    \end{tabular}%
    \end{adjustbox}
    \vspace{-5mm}
\end{table}

\subsubsection{Process}
As a foundation of test-driven code generation, test quality plays a critical role in determining the code generation effectiveness. 
RQ4 aims to systematically evaluate the quality of the final test sets retained by different test-driven code generation techniques. 
To this end, we use test accuracy and test coverage as proxies for test reliability and diversity, respectively. Both metrics are computed per task and macro-averaged within each benchmark:
\begin{itemize}[label=\textbullet, labelindent=0pt, leftmargin=*, labelsep=0.5em]
    \item \textbf{Test Accuracy}: measures the proportion of retained test cases that pass correctness validation. 
    We validate retained tests against the golden tests and golden implementations provided by each benchmark to assess each technique's ability to generate valid tests.
    
    \item \textbf{Test Coverage}: measures the proportion of source code lines in the golden implementation covered by retained tests. 
    For SWE-bench, coverage is restricted to the target lines identified by the golden patch. 
    To avoid overestimating test quality due to incorrect tests, we calculate coverage exclusively using tests that pass correctness validation.
\end{itemize}
Regarding the evaluation subjects, we select seven baselines capable of autonomously generating test cases, i.e., CodeT, PBT-gen, AgentCoder, PGS, Otter, TDFlow, and SWE-Doctor. 
We exclude $\mu$FiX and TGen because they directly use public test cases (provided by the benchmarks) rather than generating tests autonomously. 
Furthermore, calculating both test accuracy and test coverage requires golden tests and golden implementations provided by the benchmarks.
Accordingly, we select USACO and SWE-bench as our evaluation benchmarks, ensuring that test quality can be assessed against consistent and verifiable golden standards.

\subsubsection{Results}
Table~\ref{tab:accuracy_coverage} presents the comparison between \tech{} and the baselines in terms of test accuracy and test coverage. 

\noindent
\textbf{Test Accuracy.}
\tech{} consistently achieves the best performance across all three LLMs and both benchmarks. 
Specifically, \tech{} improves test accuracy by 16.00\%$\sim$48.70\% on average compared with the baselines.
This result indicates that \tech{} is more effective at generating test cases whose behavior conforms to that of the golden implementations, thereby reducing the risk of incorrect tests affecting the code generation process. 
In test-driven code generation, higher test accuracy provides a more trustworthy basis for program verification, reduces erroneous judgments caused by invalid tests, and mitigates the risk of misleading feedback. 
These findings also help explain the performance improvements achieved by \tech{} in RQ1.

\noindent
\textbf{Test Coverage.}
\tech{} also consistently outperforms all baselines across the three LLMs and both benchmarks. 
Specifically, \tech{} achieves an average relative improvement of 2.75\%$\sim$11.58\% in test coverage over the baselines.
This result demonstrates that \tech{} not only generates more accurate tests but also covers a broader range of code lines in the golden implementations. 
Higher test coverage enables generated code to be evaluated across a wider range of execution scenarios, providing more comprehensive execution feedback for subsequent fault localization and repair. 
Consequently, improved coverage further strengthens the role of tests in guiding the overall code generation process.

Furthermore, the two-sided exact \textit{Wilcoxon signed-rank}~\cite{wilcoxon1963critical} tests on paired per-task scores at a significance level of $\alpha = 0.05$ yield $p < 2.5 \times 10^{-4}$, indicating that \tech{} significantly outperforms all baselines in test accuracy and test coverage.
Compared with the baseline techniques, \tech{} provides more reliable and comprehensive testing guidance in two complementary ways: improving test accuracy to reduce misleading feedback from incorrect tests, and expanding the coverage of valid tests to strengthen the verification of generated code. 
These findings provide empirical evidence for the effectiveness of \tech{} from the perspective of test quality and are consistent with the code generation improvements observed in RQ1.

\begin{tcolorbox}\textbf{RQ4 Summary:}
\tech{} consistently achieves the best test accuracy and test coverage, with average improvements of 26.18\% and 7.71\%, respectively, over the baselines.
These results provide empirical evidence that the code generation improvements achieved by \tech{} are accompanied by higher test accuracy and line coverage, consistent with our goal of improving test reliability and diversity.
\end{tcolorbox}

\section{Threats to Validity}
\label{sec:threats}

\noindent
\textbf{Internal Validity.}
The stochastic nature of LLMs may introduce variability into the experimental results, potentially affecting the reliability of our findings. 
To mitigate this threat, we apply consistent experimental configurations across all techniques, including temperature settings, refinement budgets, timeout configurations, and execution environments. 
Furthermore, we repeat the main experiments for \tech{} and all baselines two additional times.
The standard deviations of \textit{Pass@1} and \textit{AvgPassRatio}, computed across the three runs within each technique--model--benchmark setting and then averaged across settings, are 0.013 and 0.009, respectively, on the $[0,1]$ scale.
For each technique and metric, pairwise \textit{Wilcoxon signed-rank} tests on matched model--benchmark scores yield $p>0.55$ for all three pairs of runs.
The observed standard deviations suggest limited average variation across these runs, although model stochasticity remains a potential source of variability.

\noindent
\textbf{Construct Validity.}
Our evaluation metrics may not fully capture all dimensions of code generation and test quality. 
To reduce the risk of relying on a single operationalization of quality, we employ complementary metrics that assess different aspects of performance. 
Specifically, \textit{Pass@1} and \textit{AvgPassRatio} measure code generation effectiveness from the perspectives of overall task success and test-case pass rates, respectively, while test accuracy and test coverage assess the correctness and coverage of generated tests. 
By combining these metrics, we obtain a more comprehensive assessment of both the generated code and the generated tests. 
Future work will encompass more aspects of software quality, such as maintainability and robustness.

\noindent
\textbf{External Validity.}
The generalizability of our findings may be limited by the selection of LLMs, benchmarks, and baselines. 
To mitigate this threat, we evaluate \tech{} using three representative LLMs across six code generation benchmarks and compare it with nine baselines covering diverse test-driven code generation techniques. 
This experimental design enables us to examine the effectiveness and efficiency of \tech{} across multiple models and benchmarks. 
However, the evaluated models, benchmarks, and baselines cannot represent the full diversity of code generation scenarios. 
Future work will extend our evaluation to more models and benchmarks to further assess the generalizability of our findings.

\section{Related Work}
\label{sec:related_work}

Recent advances in LLMs have substantially improved the capabilities of automated code generation~\cite{jiang2026survey}.
To further enhance LLM code generation performance, an increasing body of research has explored test-driven approaches inspired by TDD, incorporating human-authored or automatically generated tests into code generation, candidate selection, and program repair~\cite{mathews2024test,chen2025revisit}.
Our work is closely related to three areas: test generation, test-driven code generation and repair, and test-driven code selection.

\noindent
\textbf{Test Generation.}
These techniques aim to construct effective tests when existing test suites are unavailable or insufficient, with particular emphasis on behavioral coverage and test correctness.
Regarding behavioral coverage, For example, CodeT~\cite{chencodet} samples multiple test cases from problem descriptions to evaluate generated programs.
Besides, PBT-gen~\cite{bose2025prompts} identifies the limitations of conventional unit-test-based evaluation and explores property-based testing to capture deeper logical constraints, thereby enabling more comprehensive behavioral assessment.
At the repository level, Otter~\cite{ahmed2025otter} generates issue-reproduction tests before a resolving patch is available, facilitating the evaluation of the repository-level code generation.
Another line of research focuses on improving test correctness and reliability.
For instance, VALTEST~\cite{taherkhani2026valtest} predicts test validity using uncertainty-based features and a classifier trained on labels obtained by executing tests against golden implementations.
ConVerTest~\cite{taherkhani2026convertest} combines majority voting during test generation with execution agreement between tests and candidate implementations to identify unreliable tests.
Interactive approaches, such as TiCoder~\cite{fakhoury2024llm} and ConTested~\cite{dong2025contested}, further involve developers in validating or correcting test expectations.

\noindent
\textbf{Test-Driven Code Generation and Repair.}
These approaches leverage test information to guide the code generation and iterative refinement of incorrect code.
For example, TGen~\cite{mathews2024test} conditions code repair on predefined tests and uses test execution results to guide subsequent revisions.
$\mu$FiX~\cite{tian2025fixing} leverages test execution feedback to refine the model's specification understanding and iteratively fix the incorrect understanding for code generation.
Beyond using test outcomes to determine whether a program passes or fails, several approaches enrich execution feedback to facilitate fault diagnosis and repair.
PGS~\cite{he2026pgs} provides property-oriented and structurally minimized feedback to guide code refinement.
SWE-Doctor~\cite{guo2026swe} derives runtime diagnoses from bug-reproduction tests that cover multiple aspects of an issue and uses these diagnoses to guide patch generation.
Chen et al.~\cite{chen2025revisit} demonstrate that erroneous self-generated tests can mislead post-execution self-debugging and investigate intermediate execution states as an alternative source of feedback.
At the workflow level, AgentCoder~\cite{huang2023agentcoder} coordinates programming, test-design, and test-execution agents to support iterative code refinement.
TDFlow~\cite{han2026tdflow} decomposes repository-level repair into patch proposal, debugging, and revision stages, with test generation as an optional component.
ConTested~\cite{dong2025contested} iteratively ranks tests according to their consistency with candidate programs, incorporates developer corrections to test outputs, and uses the corrected tests to guide program repair.

\noindent
\textbf{Test-based Code Selection.}
These techniques execute multiple candidate implementations against a test suite and use their execution outcomes to filter or rank the candidates.
For instance, CodeT~\cite{chencodet} executes generated programs against generated unit tests and ranks candidate solutions based on execution agreement across programs and tests.
MPSC~\cite{huang2024mpsc} further incorporates specifications into this process by generating candidate implementations, test cases, and specifications, constructing a tripartite graph to represent their consistency relationships, and leveraging the graph to rank and select candidate solutions.
TiCoder~\cite{fakhoury2024llm} involves users in validating generated tests or providing expected outputs, prunes code suggestions that contradict their feedback, and ranks the remaining candidates based on test results.
These approaches highlight the importance of test-based evaluation for candidate selection, whose effectiveness depends on both the correctness of test expectations and the discriminative power of the tests.

Existing research primarily addresses different aspects of the test-driven code generation process, leaving the joint consideration of test diversity, test reliability, and test utilization insufficiently explored.
Different from these approaches, \tech{} integrates these aspects into a unified test-centric code generation framework.
It jointly generates diverse unit tests and property-based tests, employs execution-based cross-validation and adaptive thresholding to curate reliable tests before code generation, and systematically utilizes the curated tests throughout requirement understanding, code verification, and iterative fault repair.
By integrating diverse test generation, reliability-aware curation, and test-guided code generation and repair, \tech{} aims to improve the functional correctness of LLM-generated code.

\section{Conclusion}
\label{sec:conclusion}
In this paper, we presented \tech{}, a test-centric code generation framework that improves LLM-generated code by enhancing test diversity, test reliability, and test utilization. 
\tech{} integrates three complementary components: Diverse Test Generation, Reliable Test Curation, and Test-Centric Code Generation, enabling tests to guide requirement understanding, code verification, and fault repair throughout the generation process. 
Extensive experiments across six benchmarks and three representative LLMs demonstrate that \tech{} consistently outperforms the applicable baseline techniques across all 18 experimental settings.
Ablation studies further confirm the contributions of its core components, while test quality analysis shows that \tech{} achieves superior test accuracy and coverage. 
These results highlight the importance of generating reliable and diverse tests and systematically leveraging test information to improve code generation. 
In future work, we plan to extend \tech{} to more LLMs, programming languages, and real-world software engineering tasks.

\bibliographystyle{ACM-Reference-Format}
\bibliography{reference}

\end{document}